\documentclass{aastex7}

\graphicspath{{./}{figures/}}

\begin{document}

\title{Evidence for a TeV Halo around B0611+22 from HAWC Observations of the IC 443 Region}

\author[]{A.~Andr\'{e}s}
\affiliation{Instituto de Astronom\'{i}a, Universidad Nacional Aut\'{o}noma de M\'{e}xico, Ciudad de M\'{e}xico, M\'{e}xico}
\email{alexis.andres1210@gmail.com}

\author[]{E.~Anita-Rangel}
\affiliation{Instituto de Astronom\'{i}a, Universidad Nacional Aut\'{o}noma de M\'{e}xico, Ciudad de M\'{e}xico, M\'{e}xico}
\email{earangel@astro.unam.mx}

\author[0000-0002-0595-9267]{M.~Araya}
\affiliation{Universidad de Costa Rica, San Jos\'{e} 2060, Costa Rica}
\email{miguel.araya@ucr.ac.cr}

\author[]{J.C.~Arteaga-Vel\'{a}zquez}
\affiliation{Universidad Michoacana de San Nicol\'{a}s de Hidalgo, Morelia, M\'{e}xico}
\email{juan.arteaga@umich.mx}


\author[0000-0002-2084-5049]{H.A.~Ayala Solares}
\affiliation{Temple University, Department of Physics, 1925 N. 12th Street, Philadelphia, PA 19122, USA}
\email[show]{hugo.ayala.solares@temple.edu}

\author[0000-0002-5529-6780]{R.~Babu}
\affiliation{Department of Physics and Astronomy, Michigan State University, East Lansing, MI, USA}
\email{baburish@msu.edu}

\author[0000-0002-3886-3739]{P.~Bangale}
\affiliation{Temple University, Department of Physics, 1925 N. 12th Street, Philadelphia, PA 19122, USA}
\email{priyadarshini.bangale@temple.edu}

\author[]{A.~Bernal}
\affiliation{Instituto de Astronom\'{i}a, Universidad Nacional Aut\'{o}noma de M\'{e}xico, Ciudad de M\'{e}xico, M\'{e}xico}
\email{abel@astro.unam.mx}

\author[0000-0002-4042-3855]{K.S.~Caballero-Mora}
\affiliation{Universidad Aut\'{o}noma de Chiapas, Tuxtla Guti\'{e}rrez, Chiapas, M\'{e}xico}
\email{karen.scm@gmail.com}

\author[0000-0003-2158-2292]{T.~Capistr\'{a}n}
\affiliation{INFN Sezione di Torino, Via P. Giuria 1, 10125 Torino, Italy}
\email{tcapistranc@gmail.com}

\author[0000-0002-8553-3302]{A.~Carrami\~{n}ana}
\affiliation{Instituto Nacional de Astrof\'{i}sica, \'{O}ptica y Electr\'{o}nica, Puebla, M\'{e}xico}
\email{alberto@inaoep.mx}


\author[0000-0002-7607-9582]{U.~Cotti}
\affiliation{Universidad Michoacana de San Nicol\'{a}s de Hidalgo, Morelia, M\'{e}xico}
\email{umberto.cotti@umich.mx}

\author[0000-0002-1132-871X]{J.~Cotzomi}
\affiliation{Facultad de Ciencias F\'{i}sico Matem\'{a}ticas, Benem\'{e}rita Universidad Aut\'{o}noma de Puebla, Puebla, M\'{e}xico}
\email{jcotzomi@yahoo.com.mx}


\author[0000-0001-9643-4134]{E.~De la Fuente}
\affiliation{Departamento de F\'{i}sica, Centro Universitario de Ciencias Exactas e Ingenierias, Universidad de Guadalajara, Guadalajara, M\'{e}xico}
\email{edfuente@gmail.com}


\author[]{P.~Desiati}
\affiliation{Dept. of Physics and Wisconsin IceCube Particle Astrophysics Center, University of Wisconsin{\textemdash}Madison, Madison, WI, USA}
\email{paolo.desiati@icecube.wisc.edu}

\author[0000-0002-7574-1298]{N.~Di Lalla}
\affiliation{Department of Physics, Stanford University: Stanford, CA 94305--4060, USA}
\email{niccolo.dilalla@stanford.edu}

\author[]{R.~Diaz Hernandez}
\affiliation{Instituto Nacional de Astrof\'{i}sica, \'{O}ptica y Electr\'{o}nica, Puebla, M\'{e}xico}
\email{dihera77@gmail.com}



\author[0000-0002-2987-9691]{M.A.~DuVernois}
\affiliation{Dept. of Physics and Wisconsin IceCube Particle Astrophysics Center, University of Wisconsin{\textemdash}Madison, Madison, WI, USA}
\email{duvernois@icecube.wisc.edu}

\author[0000-0003-2423-4656]{T.~Ergin}
\affiliation{Department of Physics, Wright State University, Dayton, OH, USA}
\email{ergin.tulun@gmail.com}

\author[0000-0001-7074-1726]{C.~Espinoza}
\affiliation{Instituto de F\'{i}sica, Universidad Nacional Aut\'{o}noma de M\'{e}xico, Ciudad de M\'{e}xico, M\'{e}xico}
\email{m.catalina@fisica.unam.mx}


\author[0000-0002-0173-6453]{N.~Fraija}
\affiliation{Instituto de Astronom\'{i}a, Universidad Nacional Aut\'{o}noma de M\'{e}xico, Ciudad de M\'{e}xico, M\'{e}xico}
\email{nifraija@astro.unam.mx}


\author[0000-0002-4188-5584]{J.A.~García-González}
\affiliation{Tecnologico de Monterrey, Escuela de Ingenier\'{i}a y Ciencias, Ave. Eugenio Garza Sada 2501, Monterrey, N.L., M\'{e}xico, 64849}
\email{anteus79@tec.mx}

\author[]{F.~Garfias}
\affiliation{Instituto de Astronom\'{i}a, Universidad Nacional Aut\'{o}noma de M\'{e}xico, Ciudad de M\'{e}xico, M\'{e}xico}
\email{fergar@astro.unam.mx}

\author[]{N.~Ghosh}
\affiliation{Department of Physics, Michigan Technological University, Houghton, MI, USA}
\email{nghosh1@mtu.edu}

\author[0009-0008-5204-6875]{S.~Giri}
\affiliation{Institute of Nuclear Physics Polish Academy of Sciences, PL-31342 IFJ-PAN, Krakow, Poland}
\email{suvendu.giri@ifj.edu.pl}


\author[0000-0002-5209-5641]{M.M.~Gonz\'{a}lez}
\affiliation{Instituto de Astronom\'{i}a, Universidad Nacional Aut\'{o}noma de M\'{e}xico, Ciudad de M\'{e}xico, M\'{e}xico}
\email{magda@astro.unam.mx}

\author[]{J.A.~Gonz\'{a}lez}
\affiliation{Universidad Michoacana de San Nicol\'{a}s de Hidalgo, Morelia, M\'{e}xico}
\email{jose.gonzalez.c@umich.mx}



\author[]{J.~Gyeong}
\affiliation{Department of Physics, Sungkyunkwan University, Suwon 16419, South Korea}
\email{kyoungjh1011@naver.com}



\author[0000-0001-5169-723X]{I.~Herzog}
\affiliation{Department of Physics and Astronomy, Michigan State University, East Lansing, MI, USA}
\email{herzogia@msu.edu}


\author[0000-0002-3808-4639]{D.~Huang}
\affiliation{Department of Physics and Astronomy, University of Delaware, Newark, DE, USA}
\email{dezhih@udel.edu}



\author[]{A.~Iriarte}
\affiliation{Instituto de Astronom\'{i}a, Universidad Nacional Aut\'{o}noma de M\'{e}xico, Ciudad de M\'{e}xico, M\'{e}xico}
\email{airiarte@astro.unam.mx}

\author[]{S.~Kaufmann}
\affiliation{Universidad Politecnica de Pachuca, Pachuca, Hgo, M\'{e}xico}
\email{skaufmann13@googlemail.com}

\author[0009-0004-7318-3837]{R.~Kirk}
\affiliation{Temple University, Department of Physics, 1925 N. 12th Street, Philadelphia, PA 19122, USA}
\email{renee.kirk@temple.edu}


\author[0000-0002-2153-1519]{J.S.~Lee}
\affiliation{Department of Physics, Yonsei University, Seoul, Republic of Korea}
\email{jason.lee@yonsei.ac.kr}

\author[0000-0001-5516-4975]{H.~Le\'{o}n Vargas}
\affiliation{Instituto de F\'{i}sica, Universidad Nacional Aut\'{o}noma de M\'{e}xico, Ciudad de M\'{e}xico, M\'{e}xico}
\email{hleonvar@fisica.unam.mx}

\author[0000-0003-2696-947X]{J.T.~Linnemann}
\affiliation{Department of Physics and Astronomy, Michigan State University, East Lansing, MI, USA}
\email{linneman@msu.edu}

\author[0000-0001-8825-3624]{A.L.~Longinotti}
\affiliation{Instituto de Astronom\'{i}a, Universidad Nacional Aut\'{o}noma de M\'{e}xico, Ciudad de M\'{e}xico, M\'{e}xico}
\email{alonginotti@astro.unam.mx}

\author[0000-0003-2810-4867]{G.~Luis-Raya}
\affiliation{Universidad Politecnica de Pachuca, Pachuca, Hgo, M\'{e}xico}
\email{gilura6969@hotmail.com}

\author[0000-0001-8088-400X]{K.~Malone}
\affiliation{Los Alamos National Laboratory, Los Alamos, NM, USA}
\email{kmalone@lanl.gov}

\author[0000-0001-9052-856X]{O.~Martinez}
\affiliation{Facultad de Ciencias F\'{i}sico Matem\'{a}ticas, Benem\'{e}rita Universidad Aut\'{o}noma de Puebla, Puebla, M\'{e}xico}
\email{omartin@fcfm.buap.mx}

\author[0000-0002-2824-3544]{J.~Mart\'{i}nez-Castro}
\affiliation{Centro de Investigaci\'on en Computaci\'on, Instituto Polit\'ecnico Nacional, M\'exico City, M\'exico.}
\email{macj@cic.ipn.mx}

\author[0000-0002-2610-863X]{J.A.~Matthews}
\affiliation{Dept of Physics and Astronomy, University of New Mexico, Albuquerque, NM, USA}
\email{johnm@unm.edu}

\author[0000-0002-8390-9011]{P.~Miranda-Romagnoli}
\affiliation{Universidad Aut\'{o}noma del Estado de Hidalgo, Pachuca, M\'{e}xico}
\email{pa.miranda.r@gmail.com}



\author[0000-0002-1114-2640]{E.~Moreno}
\affiliation{Facultad de Ciencias F\'{i}sico Matem\'{a}ticas, Benem\'{e}rita Universidad Aut\'{o}noma de Puebla, Puebla, M\'{e}xico}
\email{emoreno@fcfm.buap.mx}

\author[0000-0002-7675-4656]{M.~Mostaf\'{a}}
\affiliation{Department of Physics and Astronomy, University of Missouri--Kansas City, 5000 Holmes St., Kansas City, MO 64110, USA}
\email{miguel.mostafa@umkc.edu}

\author[0000-0002-7576-4799]{M.~Najafi}
\affiliation{Department of Physics, Michigan Technological University, Houghton, MI, USA}
\email{mnajafi@mtu.edu}

\author[0000-0003-1059-8731]{L.~Nellen}
\affiliation{Instituto de Ciencias Nucleares, Universidad Nacional Aut\'{o}noma de M\'{e}xico, Ciudad de M\'{e}xico, M\'{e}xico}
\email{lukas@nucleares.unam.mx}

\author[0009-0008-6550-4425]{Y.~Niroula}
\affiliation{Temple University, Department of Physics, 1925 N. 12th Street, Philadelphia, PA 19122, USA}
\email{yubraj.niroula@temple.edu}




\author[0000-0002-5448-7577]{N.~Omodei}
\affiliation{Department of Physics, Stanford University: Stanford, CA 94305--4060, USA}
\email{nicola.omodei@stanford.edu}

\author[0009-0009-2481-6921]{M.~Osorio-Archila}
\affiliation{Instituto de Astronom\'{i}a, Universidad Nacional Aut\'{o}noma de M\'{e}xico, Ciudad de M\'{e}xico, M\'{e}xico}
\email{jmosorio@astro.unam.mx}


\author[0000-0001-5998-4938]{E.G.~Pérez-Pérez}
\affiliation{Universidad Politecnica de Pachuca, Pachuca, Hgo, M\'{e}xico}
\email{egperezp@yahoo.com.mx}

\author[]{E.~Ponce}
\affiliation{Facultad de Ciencias F\'{i}sico Matem\'{a}ticas, Benem\'{e}rita Universidad Aut\'{o}noma de Puebla, Puebla, M\'{e}xico}
\email{eponce@fcfm.buap.mx}

\author[]{S.~Recchia}
\affiliation{Institute of Nuclear Physics Polish Academy of Sciences, PL-31342 IFJ-PAN, Krakow, Poland}
\email{sarah.recchia@ifj.edu.pl}

\author[0000-0002-6524-9769]{C.D.~Rho}
\affiliation{Department of Physics, Sungkyunkwan University, Suwon 16419, South Korea}
\email{no397@naver.com}

\author[]{A.~Rodriguez Parra}
\affiliation{Universidad Michoacana de San Nicol\'{a}s de Hidalgo, Morelia, M\'{e}xico}
\email{ancelmo.rodriguez@umich.mx}

\author[0000-0003-1327-0838]{D.~Rosa-Gonz\'{a}lez}
\affiliation{Instituto Nacional de Astrof\'{i}sica, \'{O}ptica y Electr\'{o}nica, Puebla, M\'{e}xico}
\email{danrosa@inaoep.mx}

\author[0000-0002-4204-5026]{M.~Roth}
\affiliation{Los Alamos National Laboratory, Los Alamos, NM, USA}
\email{mattroth@lanl.gov}



\author[0000-0001-6079-2722]{A.~Sandoval}
\affiliation{Instituto de F\'{i}sica, Universidad Nacional Aut\'{o}noma de M\'{e}xico, Ciudad de M\'{e}xico, M\'{e}xico}
\email{asandoval@fisica.unam.mx}



\author[]{J.~Serna-Franco}
\affiliation{Instituto de F\'{i}sica, Universidad Nacional Aut\'{o}noma de M\'{e}xico, Ciudad de M\'{e}xico, M\'{e}xico}
\email{j_serna@ciencias.unam.mx}

\author[0000-0003-4569-4571]{S.~Shankar}
\affiliation{Temple University, Department of Physics, 1925 N. 12th Street, Philadelphia, PA 19122, USA}
\email{surya.shankar.rajendra.kumar@temple.edu}

\author[]{M.~Shin}
\affiliation{Department of Physics, Sungkyunkwan University, Suwon 16419, South Korea}
\email{minjishin23@gmail.com}


\author[]{Y.~Son}
\affiliation{Department of Physics, Sungkyunkwan University, Suwon 16419, South Korea}
\email{youngwan.son@cern.ch}

\author[0000-0002-1492-0380]{R.W.~Springer}
\affiliation{Department of Physics and Astronomy, University of Utah, Salt Lake City, UT, USA}
\email{wayne.springer@utah.edu}

\author[]{O.~Tibolla}
\affiliation{Universidad Politecnica de Pachuca, Pachuca, Hgo, M\'{e}xico}
\email{omar.tibolla@gmail.com}

\author[0000-0001-9725-1479]{K.~Tollefson}
\affiliation{Department of Physics and Astronomy, Michigan State University, East Lansing, MI, USA}
\email{tollefson@pa.msu.edu}

\author[0000-0002-1689-3945]{I.~Torres}
\affiliation{Instituto Nacional de Astrof\'{i}sica, \'{O}ptica y Electr\'{o}nica, Puebla, M\'{e}xico}
\email{ibrahim.torres23@gmail.com}



\author[0000-0001-6798-353X]{X.~Wang}
\affiliation{Department of Physics, Missouri University of Science and Technology, Rolla, MO, USA}
\email{xiaojiewang@mst.edu}

\author[]{Z.~Wang}
\affiliation{Department of Physics, Missouri University of Science and Technology, Rolla, MO, USA}
\email{zhen@umd.edu}

\author[0000-0003-2141-3413]{I.J.~Watson}
\affiliation{University of Seoul, Seoul, Rep. of Korea}
\email{ian.james.watson@cern.ch}

\author[0009-0005-7243-1402]{H.~Wu}
\affiliation{Dept. of Physics and Wisconsin IceCube Particle Astrophysics Center, University of Wisconsin{\textemdash}Madison, Madison, WI, USA}
\email{hwu298@wisc.edu}

\author[0009-0006-3520-3993]{S.~Yu}
\affiliation{Department of Physics, Pennsylvania State University, University Park, PA, USA}
\email{sjy5345@psu.edu}

\author[0000-0002-9307-0133]{S.~Yun-C\'{a}rcamo}
\affiliation{Department of Physics, Drexel University, 3141 Chestnut Street, Philadelphia, PA 19104, USA}
\email{sy645@drexel.edu}

\author[]{X.~Zhang}
\affiliation{Institute of Nuclear Physics Polish Academy of Sciences, PL-31342 IFJ-PAN, Krakow, Poland}
\email{xiyingzhangxyz@gmail.com}

\author[0000-0003-0513-3841]{H.~Zhou}
\affiliation{Tsung-Dao Lee Institute \& School of Physics and Astronomy, Shanghai Jiao Tong University, 800 Dongchuan Rd, Shanghai, SH 200240, China}
\email{hao_zhou@sjtu.edu.cn}

\author[0000-0002-8528-9573]{C.~de Le\'{o}n}
\affiliation{Universidad Michoacana de San Nicol\'{a}s de Hidalgo, Morelia, M\'{e}xico}
\email{cederik.de.leon@umich.mx}

\collaboration{all}{HAWC Collaboration}

\begin{abstract}

Previous HAWC observations of the IC 443 region showed that a new extended component is also present in the region, independent from the emission of the supernova remnant. This extended source has a relatively hard spectrum with an index of $-2.55^{+0.05}_{-0.06}$ assuming a simple power law. In this new study, we found evidence that makes this source a strong candidate to be a TeV halo, with the pulsar B0611+22 as the likely source of the injected electrons. Using a simple halo model, where the electron spectrum is assumed to be a power law with exponential cutoff at 100 TeV, we find a spectral index of $0.6\pm0.4$, with a fraction of  $0.17\pm0.05$ of the spin-down luminosity going to accelerate electrons. The measured diffusion coefficient around the halo is strongly suppressed, with a value of $\log_{10} (D/{\rm cm^{2}\,s^{-1}}) \sim 28$ at an electron energy of 100 TeV, about two orders of magnitude below the average interstellar medium value of $\log_{10} (D/{\rm cm^{2}\,s^{-1}}) \sim 30$. This gives a diffusion radius of 56~pc (1$^{\circ}$ size at 3.5 kpc) at an electron energy of 100~TeV. This new halo candidate helps us increase our understanding of this source population in our Galaxy. 

\end{abstract}

\keywords{\uat{High Energy astrophysics}{739} --- \uat{Gamma-rays}{637} --- \uat{Pulsars}{1306}}


\section{Introduction}\label{sec:intro}

Recent observations of the IC 443 region with the High Altitude Water Cherenkov (HAWC) observatory~\citep{hawcIC443} and with the Large High Altitude Air Shower Observatory (LHAASO)~\citep{lhaaso2026IC443}, confirmed the detection of the IC 443 supernova remnant (SNR) at TeV energies. These observations showed that this SNR, through its interaction with molecular clouds, could be a PeVatron, with LHAASO placing a 95\% lower limit of $\sim$300 TeV on the maximum energy of accelerated protons.

Interestingly, these same observations also revealed the existence of a spatially distinct extended gamma-ray source, with the origin of this component not immediately explained by the SNR alone. In \cite{hawcIC443}, we tested some possible scenarios to explain the emission. First, hadronic emission from cosmic rays accelerated by the remnant, escaping the SNR, diffusing and then interacting with molecular clouds further away from the acceleration region. However, the expected morphology of the molecular clouds was not consistent with the observed emission, leaving still some unaccounted emission left in the residual sky map. Second, we considered a population of unresolved sources. Based on the HAWC and LHAASO source catalogs, \cite{resUnresSources} and \cite{resUnresSources2} estimated that, in the outer Galaxy where IC 443 is located, unresolved sources account for only $\sim$10--30\% of the diffuse emission measured by LHAASO (decreasing from $\sim$28\% to $\sim$7\% with increasing energy in \citealt{resUnresSources2}), with most of the diffuse flux expected to be interstellar emission. Observations at other wavelengths did not show any possible sources that could count as possible unresolved sources for HAWC other than the pulsar B0611+22, which is spatially coincident  with the HAWC extended source. This pulsar was discovered by \cite{b0611P22}. It is a radio pulsar with a characteristic age of 89~kyr, a spin-down luminosity of $\dot{E}\!=\!6.24\!\times\!10^{34}$~erg~s$^{-1}$~\citep{atnf}, and a parallax distance of 3.5~kpc~\citep{pulsarDist}. Using the results in \cite{hawcIC443} and properties of the pulsar we found, based on the model by \cite{halos2}, that the pulsar is capable of producing a TeV halo.

TeV halos are extended inverse Compton structures that appear to be common around middle-aged pulsars~\citep{hawcHalos}, produced by high-energy leptons that have escaped the pulsar wind nebula (PWN) and propagate diffusively into the interstellar medium. The first were detected by HAWC around Geminga and PSR~B0656+14 (Monogem)~\citep{hawcGeminga}. In Geminga and Monogem, the inferred diffusion coefficient is about two orders of magnitude below the interstellar medium average, confining the emission to tens of parsecs \citep{hawcGeminga,hawcGeminga2024}, although whether slow diffusion is a general property of TeV halos is still debated. Alternative propagation scenarios, such as anisotropic diffusion along the magnetic field or the transition from ballistic to diffusive transport, can reproduce some halo profiles without a strongly suppressed diffusion coefficient \citep{liuYanZhang2019,recchia2021}, but these scenarios face difficulties for the halo population as a whole \citep{bao2022,delaTorreLuque2022}. The definition of a TeV halo is also not unique. Some definitions require that the pulsar dominates and inhibits particle diffusion in the halo region \citep{halos1,sudoh2019}, while \cite{halos2} define it through the energy density of the escaped electrons relative to that of the interstellar medium, meaning that the pulsar does not dominate the dynamics of the region anymore. 
According to \cite{halos2}, these objects appear after the pulsar has escaped its SNR, with a PWN that is now smaller than the halo.


The LHAASO collaboration has independently detected extended gamma-ray emission in the same region \citep{LHAASOIC443}. However, the centroid of their detection is located 0.81$^{\circ}$ away from the HAWC one. LHAASO's analysis found both hadronic and leptonic models consistent with the data, leaving the nature of their extended source undetermined \citep{LHAASOIC443}. 

In this work, we test the TeV halo hypothesis further, by using a simple physical model that describes these objects. Section \ref{sec:hawc} presents the detector and the dataset used in this analysis. We review the halo model used in Section \ref{sec:ICHalo}, and present the analysis and results in Section \ref{sec:results}. We discuss the results in Section \ref{sec:discussion}, and we present our final remarks in the Conclusion.

\section{The HAWC Observatory and the Dataset}\label{sec:hawc}
The HAWC observatory studies the gamma-ray sky in the energy range of a few hundred of GeV to a few hundred of TeV. Located at 4100~m a.s.l. in central Mexico, it is a surface array that samples extensive air showers that are produced by cosmic rays and gamma rays interacting with the atmosphere. The detector is composed of 300 steel tanks containing 180,000~L of water each. Water is used as the dielectric medium to produce the Cherenkov light. This light is detected by four photomultipliers (PMTs), three 8-inch PMTs and one central 10-inch PMT. The PMTs are anchored to the bottom of the tanks and facing upward. Since becoming fully operational in 2015, HAWC has operated with a duty cycle of $>$95\%. It has an instantaneous field of view of 2~sr, covering two-thirds of the sky every day \citep{hawc,3hwc,HAWCNIM}.

By using the trigger time and measured charge in each PMT, we recover the direction and energy of the primary particle that produced an extensive air shower in the atmosphere. For the energy reconstruction of the primary particle we use the method based on the shower profile (hereafter, the Energy Estimator; EE), described in \cite{hawcp5}.

The data that we use here spans from 2015 to 2024, with a total livetime of 3070 days, compared to the 2966 days from \cite{hawcIC443}. 
The data is binned first based on the fraction of triggered PMTs during a shower event. We denote this fraction $f_{\rm hit}$. We also distinguish between events that have their reconstructed core inside the main array and outside the main array. To calculate the spectral energy distribution (SED), we further bin the data based on their reconstructed energy, using the aforementioned EE scheme. Requiring the full detector to be operational for the energy reconstruction reduces the livetime of the EE dataset to 2886 days. More recently, we have improved the data quality by applying a new gamma-hadron separation algorithm based on a machine learning method. This has improved the sensitivity of HAWC, increasing the significance of the Crab source by 19\%~\citep{hawcMLGHC}.

%

\section{A halo model}\label{sec:ICHalo}
A TeV halo is leptonic emission originating from inverse Compton scattering, where the leptons scatter off the cosmic microwave background (CMB) and the infrared and optical photons of the interstellar radiation field. In the HAWC energy range the CMB is the dominant target, since scattering on infrared and, especially, optical photons by electrons of tens of TeV is strongly suppressed by the Klein--Nishina effect. The leptons come from a pulsar and have diffused out from this central source. According to \cite{halos2}, a halo appears once a middle age pulsar ($\gtrsim 100$~kyr) has escaped its SNR. Its PWN will be smaller in size compared to the size of the TeV halo and the electron energy density will be smaller than the average energy density of the interstellar medium, implying that the region is not energetically and dynamically dominated by the pulsar anymore.
To simulate a halo, we use the public simulation tool EDGE \citep[Electron Diffusion and Gamma rays to the Earth,][]{halomodelEDGE}, which depends on the GAMERA \citep{gamera} project.
EDGE solves the diffusion equation for leptons injected by a central source, assuming spherically symmetry and isotropic diffusion:
\begin{equation}
	\frac{\partial N}{\partial t} = \nabla \cdot (D\nabla N) + \frac{\partial (bN)}{\partial E_e} + Q,
\end{equation}
where $N$ is the particle distribution as a function of time $t$ and electron energy $E_e$; $D$ is the diffusion coefficient; $b$ is the energy-loss rate; and $Q$ is the source term describing the injection of leptons by the pulsar. 
The diffusion coefficient in EDGE is defined as
\begin{equation}\label{eq:diffC}
	D(E) = D_0 \left( 1 + E/3{\rm GeV}\right)^{1/3},
\end{equation}
assuming Kolmogorov turbulence. $D_0$ is the diffusion normalization and one of the parameters that we fit for. 
For the energy losses, EDGE assumes synchrotron and inverse Compton losses. For the magnetic field entering the synchrotron-loss term we adopt $B=3 \mu G$ as done for Geminga and Monogem halos in \cite{hawcGeminga2024}.
The source term uses the pulsar properties to find the initial normalization of the injected electron spectrum. EDGE assumes a simple power law for this distribution, but for our purposes we implement a simple power law with an exponential cutoff at 100 TeV, similar to our assumption in \cite{hawcGeminga2024} when studying the Geminga and Monogem halos:
\begin{equation}
	Q(E) = Q_0 E^{-\alpha_e}\exp(-E/100{\rm TeV}),
\end{equation}
with $\alpha_e$ being the electron spectral index, and $Q_0$ being the initial injection rate which can be obtained from the pulsar spin-down luminosity:
\begin{equation}\label{eq:pulsarPower}
	\eta L(t) = \int E Q(E) dE,
\end{equation}
where L(t) is
\begin{equation}
	L(t) = L_0(1+t/\tau)^{-(n+1)/(n-1)},
\end{equation}
with $L_0$ being the initial luminosity and $\tau$ the initial spin-down timescale. We assume a braking index of $n=3$, which assumes a magnetic dipole spin-down, and $\tau\approx12$~kyr, the cooling timescale of a 100~TeV electron~\citep{hawcGeminga2024}. Here, $t$ is the time variable over which the electron injection history is integrated when evaluating the present-day particle distribution, running from 0 up to the pulsar's dynamical age $\tau_0$. Rather than using the characteristic age $\tau_c=P/(2\dot{P})$ as this upper integration limit, which assumes the pulsar was born spinning arbitrarily fast, we use the dynamical age, $\tau_0=2\tau_c/(n-1)-\tau$, which corrects for a non-zero initial spin period. EDGE, therefore, integrates the electron injection history, and evaluates $L(t)$, up to this dynamical age. The impact of the assumed cutoff energy and of the minimum injection energy on $\eta$ is discussed in Section~\ref{sec:assumptions}. 

We use EDGE because it is a publicly available tool that can be scrutinized. \citet{phect} recently showed that EDGE overestimates the gamma-ray flux; we implemented their proposed corrections and verified that our simulation results are consistent with theirs.


\section{Analysis and Results}\label{sec:results}
\subsection{Analysis Method}\label{sec:method}
We employ the maximum likelihood method to estimate the best-fit parameters of the tested models. We rely on the Multi-Mission Maximum Likelihood framework \citep[3ML,][]{threeml} with the HAWC Accelerated Likelihood \citep[HAL,][]{hal} to perform the analysis. For model comparison we rely on the likelihood ratio test, TS= $2(\ln \mathcal{L}_i- \ln\mathcal{L}_j)$ where $\mathcal{L}_{i,j}$ are the maximum likelihood values of the models. We also use the Bayesian Information Criterion (BIC), which penalizes models with additional parameters.
Since we are using a new dataset, we decided to systematically study the region again, with the same procedure that we use in the first analysis, and check if the morphology that we found in \cite{hawcIC443} is still the one that is preferred by the data. 

There are also two main differences compared to the previous analysis in \cite{hawcIC443}. First, we now use the same region of interest (ROI) as in \cite{lhaaso2026IC443}. This ROI consists of a quarter of a circle of 10$^{\circ}$ radius, forming a fan shape. It is centered at the Geminga position, with the line connecting IC 443 with Geminga as the middle of the opening angle of the fan (See left panel of Figure \ref{fig:sigMapRegion}). Our previous analysis had an ROI that cut out the Geminga region, assuming that its contribution to the emission around IC443 was minimal. With this new ROI, we include Geminga in the model. 

For the contribution from Geminga, we first fit it separately to find its best diffusion coefficient and electron spectral index with the new dataset. Then we fix these values during the fit in the IC 443 region except for the efficiency factor. Second, we model the galactic diffuse emission (GDE) also as it is modeled in LHAASO's analysis. We use the Planck survey to get the morphology of the GDE and then assume a simple broken power law function using the indices and pivot energies from \cite{lhaaso2026IC443} to model the spectrum  and fit the normalization $\Phi_0$: 

\begin{equation}\label{eq:sbpl}
	\Phi =\Phi_0\cdot10^{-14}(E/10\,{\rm TeV})^{-2.72}[1+(E/27.86\,{\rm TeV})^5]^{(2.72-2.92)/5}.
\end{equation}
 

We expect these changes to give a fair comparison between the new HAWC and LHAASO observations. 

All significance and residual maps, the model selection and parameter estimation (Sections~\ref{sec:obs} and \ref{sec:haloresults}; Tables~\ref{tab:stats}--\ref{tab:haloRes}) are performed with the $f_{\rm hit}$ binning scheme, which is our baseline. The EE binning is used only to derive the SED of the halo component (Section~\ref{sec:sedHalo}): we refit the halo model with the EE scheme and then let the normalization float in each reconstructed-energy bin. The halo-model parameters obtained with the two schemes are compared in Table~\ref{tab:schemeComp}, and their difference is included as a systematic uncertainty (Section~\ref{sec:results.syst}).

\subsection{Observations}\label{sec:obs}
\begin{figure}[!htbp]
	\centering
	\includegraphics[scale=0.5]{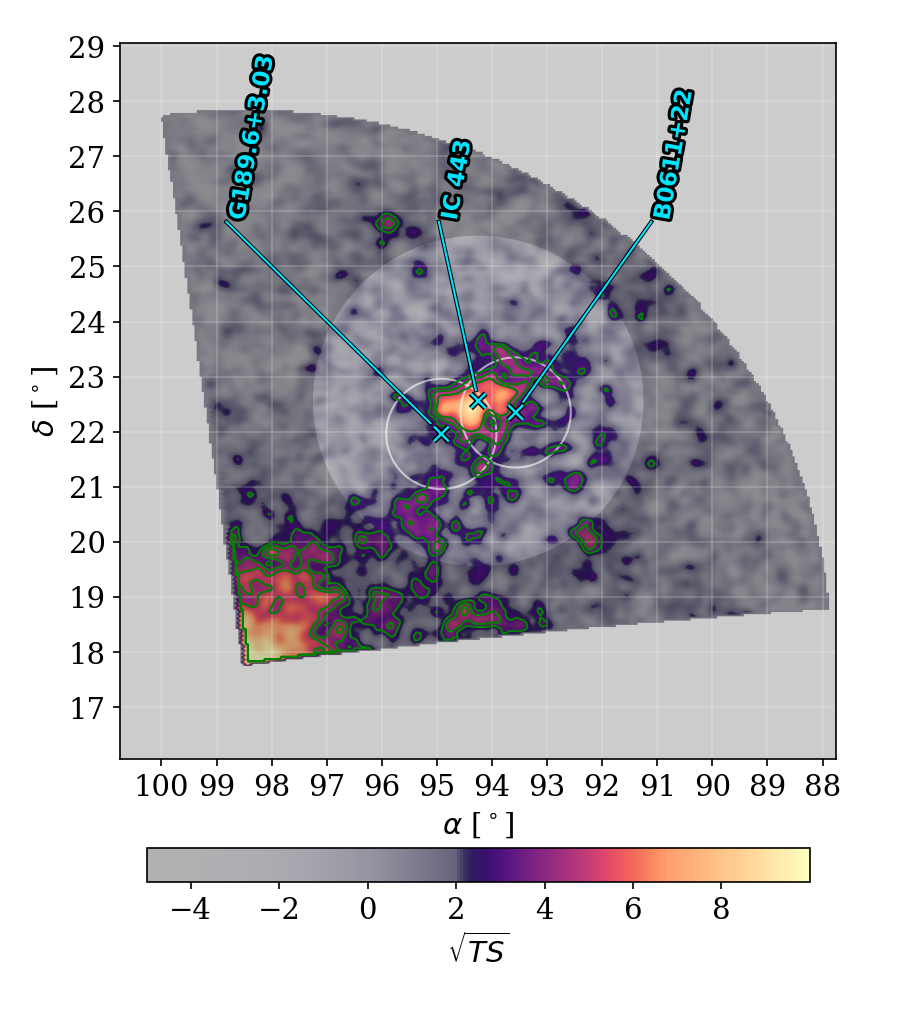}
	\includegraphics[scale=0.5]{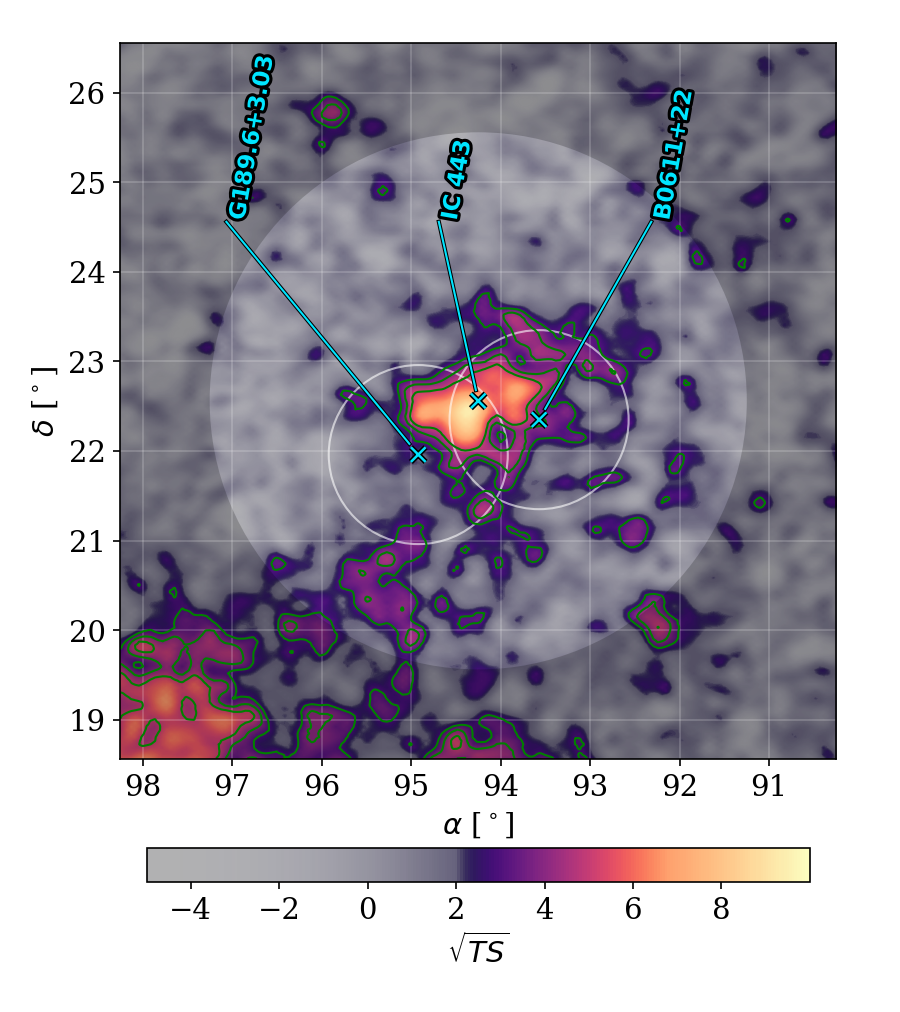}
	\caption{Significance map of the IC 443 region with the new HAWC dataset using a point source assumption. Significant emission from IC 443 is observed. Green contour lines correspond to 3, 4 and 5$\sigma$. \textbf{Left:} full ROI region which includes the emission from Geminga in the lower left corner. \textbf{Right:} a zoom in of the region in a 3$^{\circ}$-radius circle. Locations of astrophysical sources are marked in the map.}\label{fig:sigMapRegion}
\end{figure}

The significance map of the region with the new ROI is shown in Fig.~\ref{fig:sigMapRegion}. The statistical results of the different models that we try are shown in Table \ref{tab:stats}. The best-fit model (lowest BIC value), before testing the halo model, is still a point source, associated with IC 443, and an extended source, modeled as a 2D Gaussian. For both sources, we model their spectrum as a simple power law function.  The last model in the table includes a hotspot that overlaps with the SNR G189.6+3.3~\citep{asaoka1994,xrayG189IC443}, near the ionized hydrogen cloud S249~\citep{sharpless1959,ic443optKinDist}. We defer its discussion to Section \ref{sec:discussion}.

\begin{deluxetable*}{clccc}[!htbp]
\tablewidth{0pt}
\tablecaption{Statistical comparison of the models tested for the IC 443 region ($f_{\rm hit}$ scheme).\label{tab:stats}}
\tablehead{
\colhead{} & \colhead{Model Components} & \colhead{$-\ln\mathcal{L}$} & \colhead{TS vs. Model 1} & \colhead{BIC}
}
\startdata
Model 1 & GDE + Geminga                                             & 121952.45 & --     & 243931.26 \\
Model 2 & Model 1 + Point source (IC 443)                           & 121894.97 & 114.96 & 243869.03 \\
Model 3 & Model 2 + Extended source (2D Gaussian)                   & 121866.23 & 172.44 & 243851.09 \\
Model 4 & Model 2 + Extended source (halo model)                    & 121864.36 & 176.18 & 243820.99 \\
Model 5 & Model 4 + Point source near G189.6+3.3 (halo retained)   & 121856.24 & 192.42 & 243831.11 \\
\enddata
\tablecomments{TS is computed relative to Model 1. Model 4 (halo) is preferred over Model 3 (2D Gaussian) with $\Delta{\rm BIC}=30.1$; the point source near G189.6+3.3 introduced in Model 5 is discussed further in Section~\ref{sec:discussion}. Model 4 is the baseline model adopted in the rest of the paper.}
\end{deluxetable*}

\subsubsection{IC 443 observations}

Table \ref{tab:pointSource} shows the results of the point source, which we associate with IC 443. As it can be seen, the results are still consistent between what we observed before and with the new dataset. We also added a column with LHAASO's results for comparison. Both experiments agree within uncertainties. IC 443 is detected with TS=29.96 in the model with a 2D Gaussian extended source (Model 3), and 
TS=78.0 in the model with the halo (Model 4; Table~\ref{tab:stats}); in both cases its position is fixed to the best-fit position of the point-source-only fit (Model 2), while its normalization ($K$) and index ($\alpha_\gamma$) are left free. Since the results have not changed substantially, we point the reader to \cite{hawcIC443} and \cite{lhaaso2026IC443} for the discussion and implications on the IC 443 results at TeV energies.

\begin{deluxetable*}{lccc}[!htbp]
\tablewidth{0pt}
\tablecaption{Point-source (IC 443) parameters ($f_{\rm hit}$ scheme) compared with Paper~I and LHAASO.\label{tab:pointSource}}
\tablehead{
\colhead{Parameter} & \colhead{Alfaro et al. (2025)} & \colhead{LHAASO (2026)} & \colhead{This work}
}
\startdata
Right Ascension [$^\circ$]                                        & $94.42 \pm 0.06$   & $94.27 \pm 0.03$  & $94.38 \pm 0.05$ \\
Declination [$^\circ$]                                       & $22.35 \pm 0.06$   & $22.44 \pm 0.02$  & $22.45 \pm 0.05$ \\
Index $\alpha_\gamma$                                  & $-3.14 \pm 0.18$   & $-2.95 \pm 0.07$  & $-3.22 \pm 0.07$ \\
$K$ [$10^{-14}\,{\rm TeV^{-1}\,cm^{-2}\,s^{-1}}$]      & $5.9 \pm 1.3$      & $3.51 \pm 0.43$   & $7.4^{+1.0}_{-0.9}$ \\
\enddata
\tablecomments{Uncertainties are statistical only. The flux normalization $K$ is quoted at the pivot energy of each analysis: 2.3~TeV \cite[][and this work]{hawcIC443} and 3~TeV\citep{lhaaso2026IC443}.}
\end{deluxetable*}

\subsubsection{Observations of the Extended source}

\begin{figure}[!htbp]
	\centering
	\includegraphics[scale=0.5]{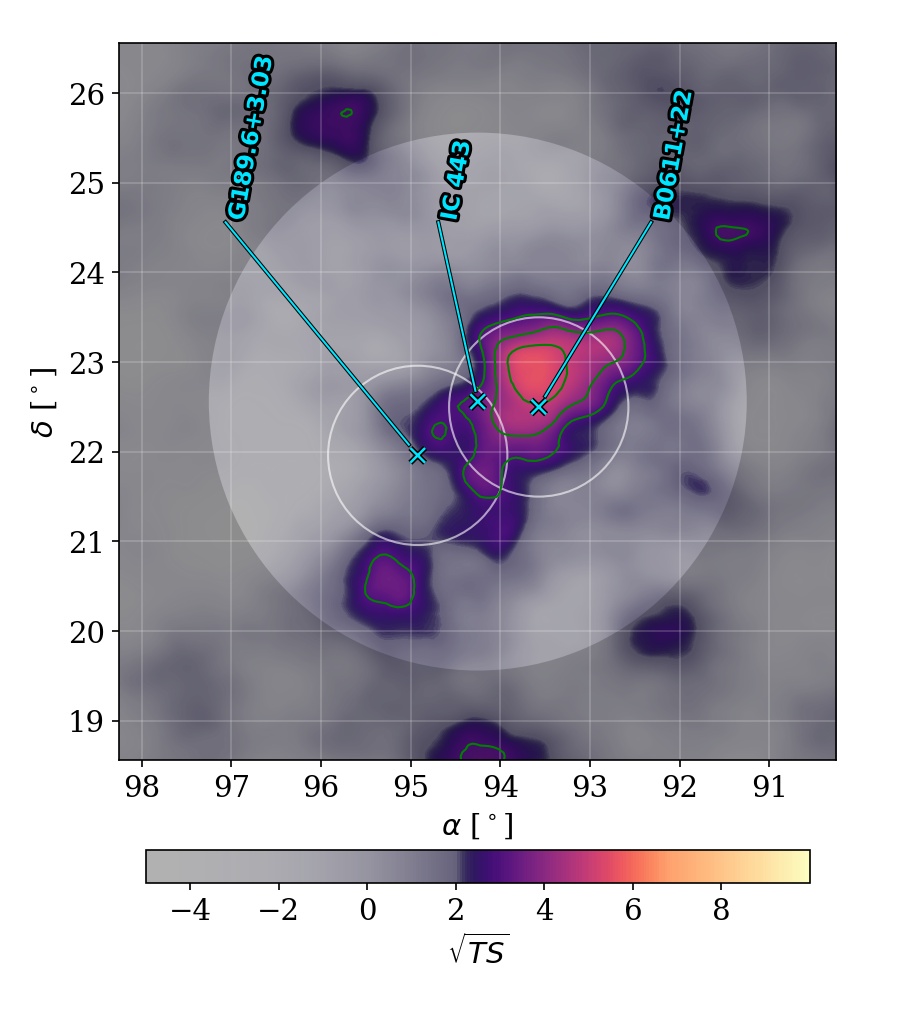}
	\includegraphics[scale=0.5]{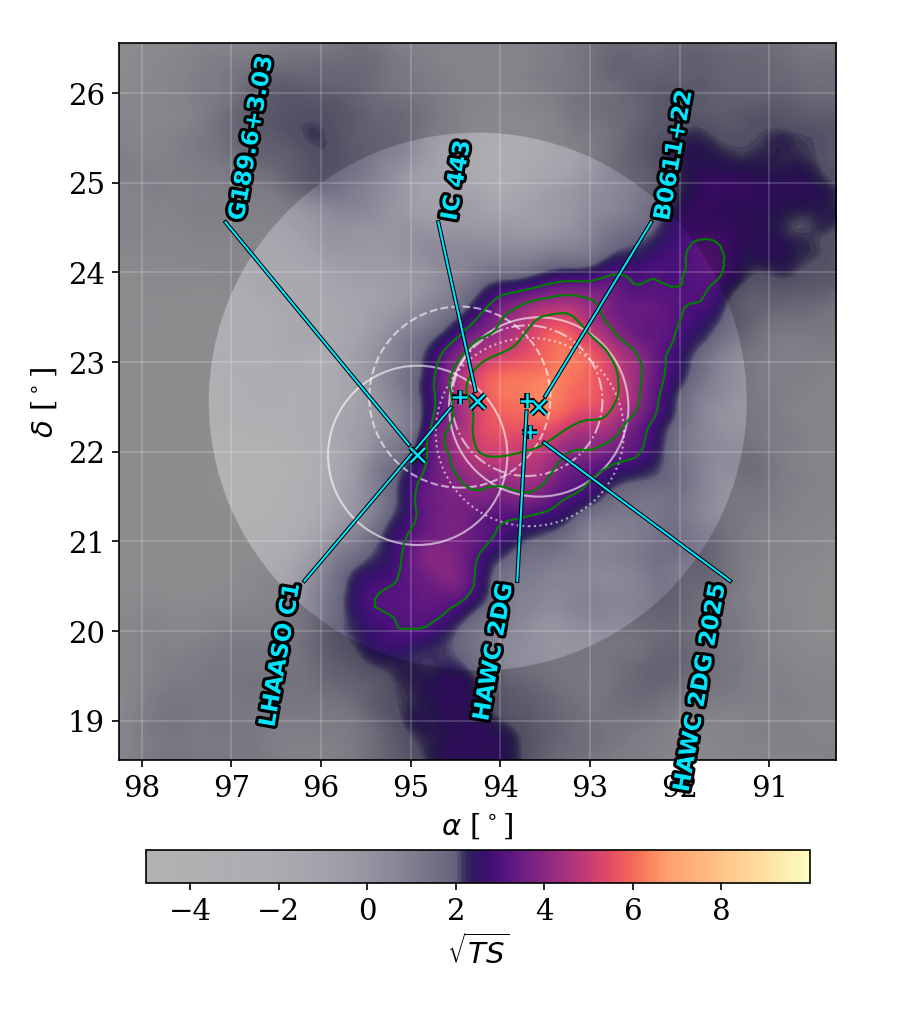}
	\caption{Skymap of the region after subtracting the contribution from the IC 443 point source. Maps are made assuming an index of -2.5 and smoothed by 0.5$^{\circ}$(left) and 1.0$^{\circ}$(right). Map on the right also includes the position of the previous HAWC's measurement \citep[Dotted line,][]{hawcIC443}, LHAASO's measurements \citep[Dashed line,][]{lhaaso2026IC443}, and this work (Dot-dash line). The new measured position of the 2D Gaussian sits closer to the pulsar B0611+22. Green contour lines correspond to 3, 4 and 5$\sigma$.}\label{fig:extSMap}
\end{figure}

Subtracting the contribution of IC 443 from the skymap shows clearly how the extended source looks in HAWC data. Fig. \ref{fig:extSMap} shows the significance map smoothed by 0.5$^{\circ}$ and 1.0$^{\circ}$. The TS of this source, assuming a 2D Gaussian morphology, is 57.50. 

Table \ref{tab:esCompare} also shows the results of the extended source. As it can be seen, the position, although still in the vicinity, is now 0.13$^{\circ}$ closer to the pulsar B0611+22, while before it was 0.29$^{\circ}$ away \citep{hawcIC443}. The best-fit extension ($\sigma$) found with the maximum likelihood method shows that now it is smaller, going from 1$^{\circ}$ to 0.84$^{\circ}$. LHAASO found their extended source to be closer to the position of the IC 443 point source. This discrepancy is further discussed in Section \ref{sec:discussion}.

\begin{deluxetable*}{lccc}[!htbp]
\tablewidth{0pt}
\tablecaption{Extended-source (2D Gaussian) parameters ($f_{\rm hit}$ scheme) compared with \cite{hawcIC443} and \cite{lhaaso2026IC443}. \label{tab:esCompare}}
\tablehead{
\colhead{Parameter} & \colhead{Alfaro et al. (2025)} & \colhead{LHAASO (2026)} & \colhead{This work}
}
\startdata
Right Ascension [$^\circ$]                                        & $93.67 \pm 0.19$              & $94.45\pm0.07$  & $93.66 \pm 0.16$ \\
Declination [$^\circ$]                                       & $22.22 \pm 0.20$              & $22.61\pm0.06$  & $22.57 \pm 0.15$ \\
$\sigma$ [$^\circ$]                                    & $1.05^{+0.21}_{-0.18}$        & $0.67\pm0.07$   & $0.84^{+0.09}_{-0.08}$ \\
Index $\alpha_\gamma$                                  & $-2.49 \pm 0.08$        & $-2.53\pm0.14$  & $-2.55^{+0.05}_{-0.06}$ \\
$K$ [$10^{-13}\,{\rm TeV^{-1}\,cm^{-2}\,s^{-1}}$]      & $3.18^{+1.37}_{-0.92}$  & $1.72\pm0.27$  & $2.18^{+0.26}_{-0.25}$ \\
\enddata
\tablecomments{Uncertainties are statistical only. Normalization $K$ is quoted at the pivot energy of each analysis: 2.3~TeV \cite[][and this work]{hawcIC443} and 3~TeV\citep{lhaaso2026IC443}. The LHAASO spectrum is a power law with exponential cutoff. The cutoff is at 19.65$\pm$8.67 TeV.  }
\end{deluxetable*}



\subsection{Halo Model Results}\label{sec:haloresults}

In \cite{hawcIC443}, there were some indications that the extended source could be a halo. In this section we show the results of this hypothesis. 
A template is generated assuming a combination of diffusion coefficient and electron spectral index. The parameter space that we scan is 0--2.5 for the spectral index ($\alpha_e$) and $10^{24.5}$--$10^{30}$ for the diffusion coefficient ($D_0$). We generated several templates, following the same procedure as in  \cite{hawcGeminga2024}, which then are used to interpolate over the parameter space mentioned above. We assume an electron energy range from $E_{\min}=1$\,GeV to $E_{\max}=500$\,TeV.
 The analysis then finds the best-fit parameters and efficiency factor. The TS of the extended source with the halo model is 61.2.

\begin{figure}[!htbp]
	\centering
	\includegraphics[scale=0.5]{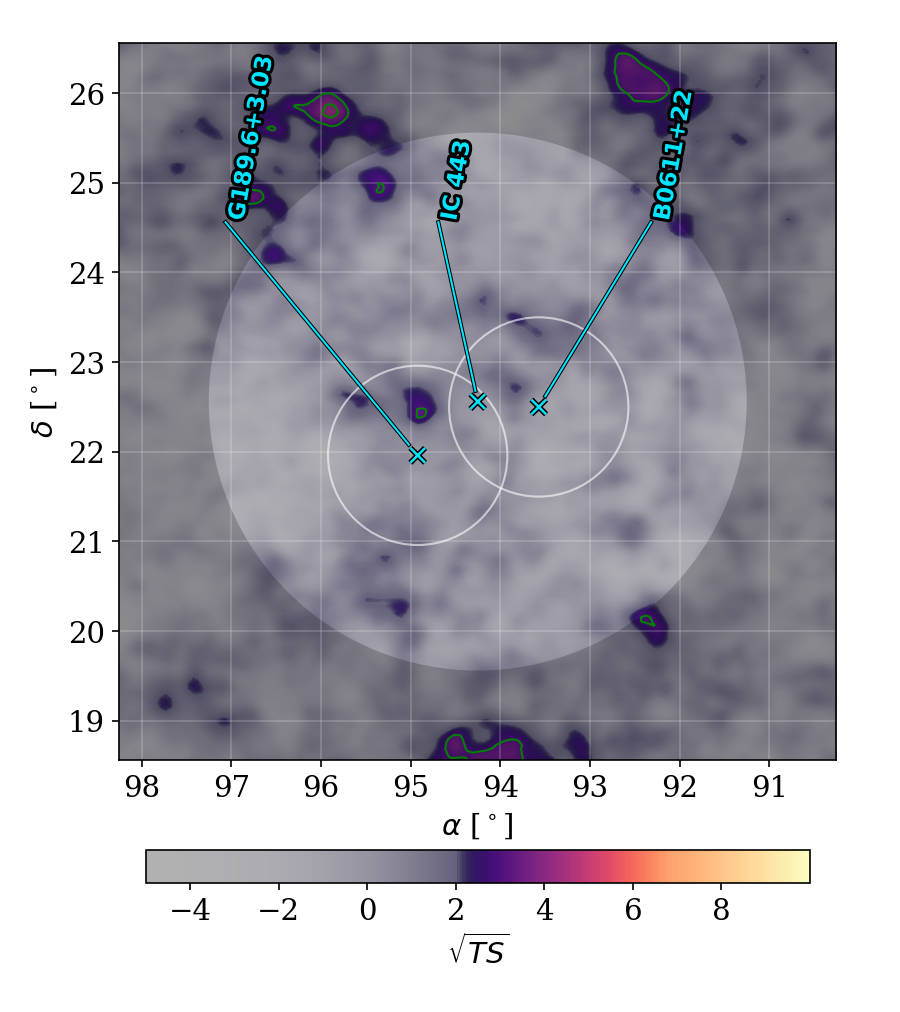}
	\includegraphics[scale=0.6]{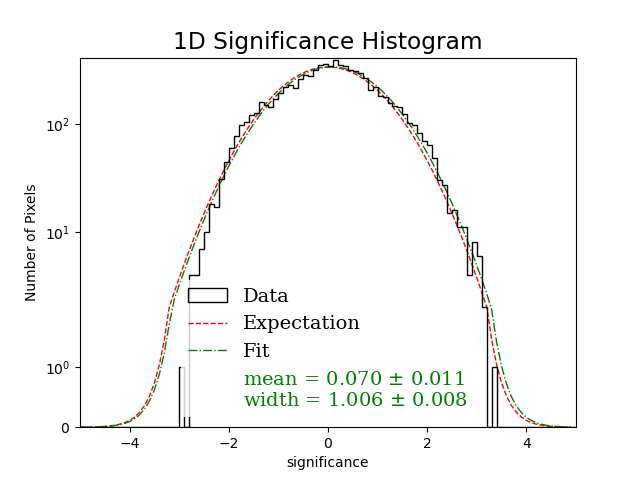}
	\caption{\textbf{Left:} Residual significance map after fitting the region with the GDE, Geminga, IC 443 and the halo. The map is made assuming and index of -3.1 and the significance is relatively flat inside the 3$^{\circ}$-radius circle. Green contour lines correspond to 3, 4 and 5$\sigma$. \textbf{Right:} Histogram of the significance in the region. The histogram matches the expected Gaussian distribution for pure background.}\label{fig:resHalo}
\end{figure}

Table \ref{tab:haloRes} shows the best parameter results of the halo model. Residual map and histogram of the significance inside a 3$^{\circ}$ radius circle is shown in Fig. \ref{fig:resHalo}. 

 We look at the BIC comparison between the halo model and the 2D Gaussian and found that the former model is preferred by the data, with a $\Delta{\rm BIC}=30.1$ (See Table \ref{tab:stats}). Therefore, the source we observe exhibits similarities in the spatial and spectral features of a TeV halo as compared to a gaussian extended emission. We discuss this further in Section \ref{sec:discussion}.

\begin{deluxetable}{lccc}[!htbp]
\tablewidth{0pt}
\tablecaption{Best-fit halo model parameters together with statistical and systematic uncertainties ($f_{\rm hit}$ scheme).\label{tab:haloRes}}
\tablehead{
\colhead{Parameter} & \colhead{Value} & \colhead{Statistical} & \colhead{Systematic}
}
\startdata
$\eta$          & $0.17$  & $\pm0.05$ & $^{+0.09}_{-0.04}$ \\
$\log_{10} D_0$ & $26.81$ & $^{+0.17}_{-0.18}$ & $^{+0.28}_{-0.09}$ \\
$\alpha_e$      & $0.6$  & $\pm0.4$  & $^{+0.4}_{-0.1}$ \\
\enddata
\tablecomments{Statistical uncertainties are 68\% intervals. Systematic uncertainties are the envelope from detector response, binning scheme, and GDE and halo model choices (Section~\ref{sec:results.syst}). The diffusion coefficient ($D_0$) is quoted at 3 GeV, based on Eq. \ref{eq:diffC}. The efficiency ($\eta$) and electron index ($\alpha_e$) are conditional on the assumed injection spectrum ($E_c=100$\,TeV, injected between 1\,GeV and 500\,TeV); the impact of this assumption is discussed in Section~\ref{sec:assumptions}.}
\end{deluxetable}

\subsubsection{Spectral Energy Distribution}\label{sec:sedHalo}

As described in Section~\ref{sec:method}, we first refit the halo model with the EE scheme. The best-fit values are compared with the $f_{\rm hit}$ result in Table~\ref{tab:schemeComp}. The two schemes, which use slightly different datasets (Section~\ref{sec:hawc}), agree within $\sim$0.5$\sigma$ (statistical only) for all three parameters. Afterwards, we fix all the parameters of the model except for the efficiency factor $\eta$, which sets the source normalization, and let it float independently in each energy bin during the likelihood analysis to find the flux value~\citep{hawc}.   Table \ref{tab:sed} presents the differential particle flux of the halo model. The energy range where the spectrum is significantly detected goes from $0.47$--$43$\,TeV.

\begin{deluxetable}{ccc}[!htbp]
\tablewidth{0pt}
\tablecaption{Comparison of the halo model parameters between the $f_{\rm hit}$ and Energy Estimator (EE) schemes.\label{tab:schemeComp}}
\tablehead{
\colhead{Parameter} & \colhead{$f_{\rm hit}$} & \colhead{EE}
}
\startdata
$\eta$                  & $0.17\pm0.05$   & $0.13^{+0.06}_{-0.04}$ \\
$\log_{10} D_0$         & $26.81^{+0.17}_{-0.18}$  & $26.69^{+0.17}_{-0.25}$ \\
$\alpha_e$              & $0.6\pm0.4$            & $0.9^{+0.3}_{-0.4}$ \\
\enddata
\tablecomments{Uncertainties are statistical only, given as 68\% intervals.}
\end{deluxetable}

\begin{deluxetable}{ccc}[!htbp]
\tablewidth{0pt}
\tablecaption{SED of the extended source.\label{tab:sed}}
\tablehead{
\colhead{Energy [TeV]} & \colhead{$E^2 dN/dE$ [$10^{-13}\,{\rm TeV\,cm^{-2}\,s^{-1}}$]} & \colhead{TS}
}
\startdata
$0.57$  & $19.9^{+13.9}_{-11.7}$ & $1.4$  \\
$1.39$  & $6.9^{+4.3}_{-3.8}$    & $1.9$  \\
$5.45$  & $5.0^{+2.4}_{-2.2}$    & $4.4$  \\
$17.9$  & $4.7 \pm 1.1$          & $19.4$ \\
$40.4$  & $1.5 \pm 0.7$          & $5.6$  \\
$112$   & $<0.76$                & $0.9$  \\
\enddata
\tablecomments{Flux points computed with the EE scheme. Energy values are the medians of the energy distributions in each bin. The bin at 112~TeV (TS$\leq1$) is quoted as an upper limit; all others are detections. Statistical uncertainties only.}
\end{deluxetable}

\begin{figure}[!htbp]
	\centering
	\includegraphics[scale=0.5]{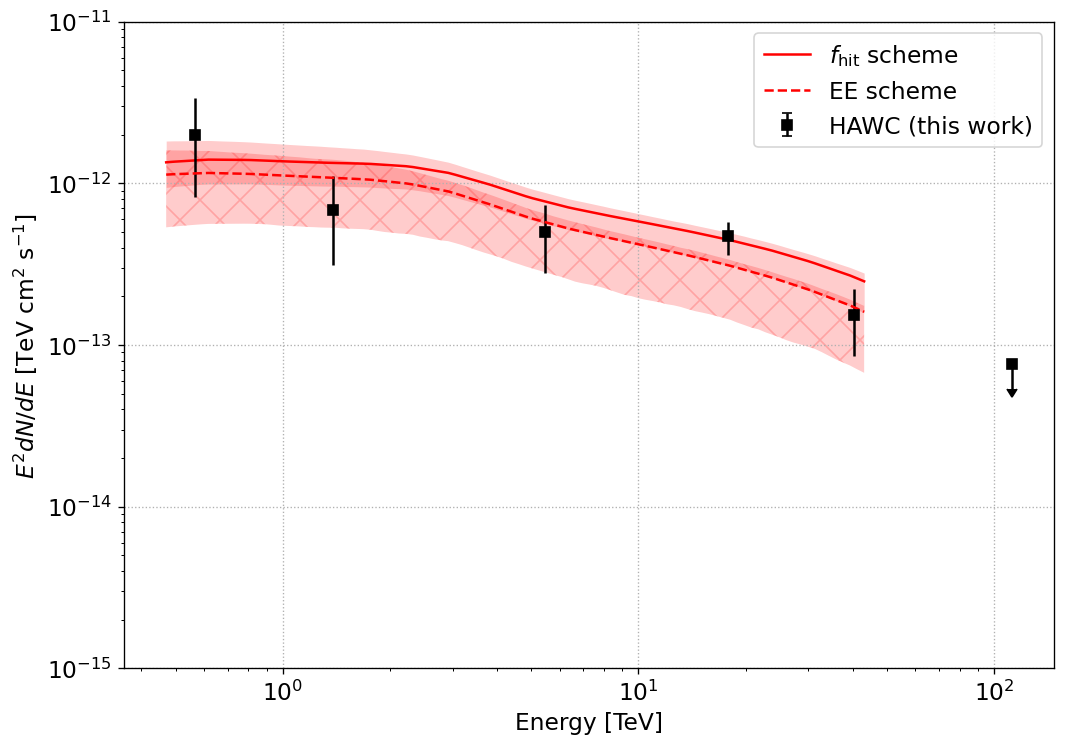}
	\caption{SED of the extended source assuming the halo model. Flux points are obtained with the EE scheme. The solid and dashed lines show the best-fit halo model for the $f_{\rm hit}$ and EE schemes, respectively. The uncertainty bands are statistical only, with the hatched band corresponding to the EE scheme. The energy range where the spectrum is significantly detected goes from $0.47$--$43$\,TeV. }\label{fig:sed}
\end{figure}

\subsubsection{Surface brightness}

\begin{figure}[!htbp]
	\centering
	\includegraphics[scale=0.5]{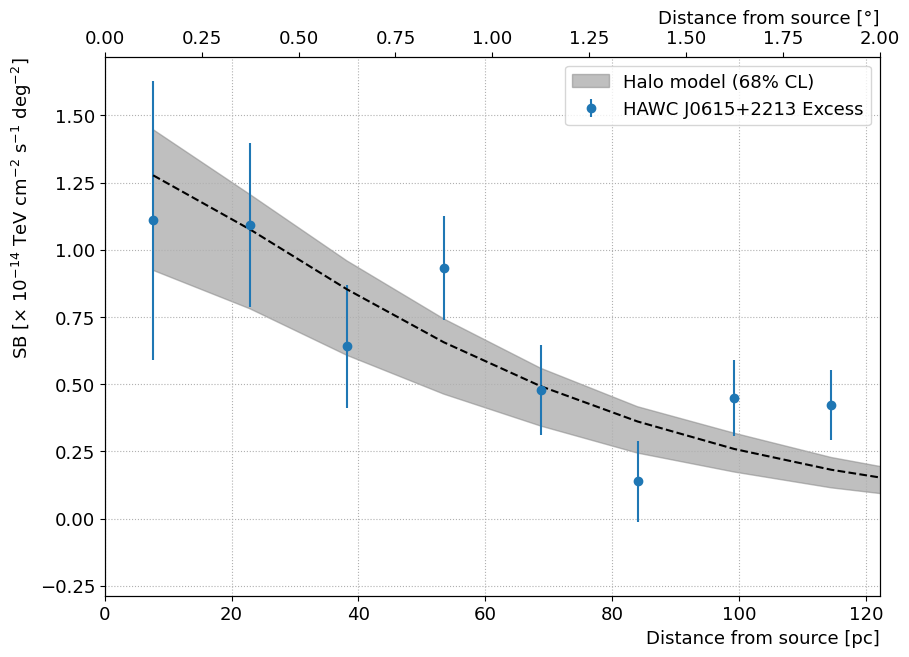}
	\caption{Surface brightness of the assumed TeV halo measured by HAWC with the $f_{\rm hit}$ scheme. The reduced $\chi^2=1.275$. The uncertainty band is statistical only. }\label{fig:surfBrightness}
\end{figure}

Figure~\ref{fig:surfBrightness} shows the surface brightness of the extended excess as a function of distance from the pulsar and the profile predicted by the best-fit halo model. The observed profile follows the expected decline in surface brightness with radius out to $\sim$115~pc and is statistically consistent with the model prediction. Comparing the measured surface brightness in the radial bins with the model, accounting for their statistical uncertainties, gives $\chi^2/{\rm dof} = 10.2/8$, corresponding to a p-value of 0.25.

\subsubsection{Systematic Effects}\label{sec:results.syst}

We identify and study the systematic effects that can affect the results of the halo analysis. The first set of systematic effects come from the detector biases.  The systematic effects of the detector include calibration performance, charge uncertainty, PMT efficiency, and PMT threshold. The second set of systematics are related to the different binning schemes that we use on the data, which include the $f_{\rm hit}$ binning and the EE binning schemes. Taking $f_{\rm hit}$ as the default, this systematic is the difference between the halo-model parameters obtained with the EE and $f_{\rm hit}$ schemes (Table~\ref{tab:schemeComp}). A third set of systematics comes from the modeling of the sources. We test the analysis with the GDE model that we use in \cite{hawcIC443}, which uses the High-Energy Radiative Messengers (HERMES) diffuse emission template, which is a spatial propagation template model based on the Diffusion Reacceleration and Advection of Galactic cosmic rays: an Open New code~\citep[DRAGON;][]{hermes,dragon}.

For the halo model, we tested two different configurations in which we changed the energy density of the target infrared and optical photon fields, while keeping the CMB fixed. As a default, we used a value of 0.3~eV cm$^{-3}$ as we did for Geminga and Monogem~\citep{hawcGeminga2024}. Since B0611+22 is farther away and lies towards the Galactic anticenter, we also used an energy density of 0.1~eV cm$^{-3}$ for both photon fields, a lower value that is expected in this part of the Galaxy \citep{VernettoLipari2016,Porter2017}. Because the CMB, which is kept fixed, dominates the inverse Compton emission in the HAWC energy range, this change has little effect on the diffusion coefficient; it mainly raises the efficiency, since fewer target photons require more electrons to produce the same gamma-ray flux.

As it was done in \cite{hawcIC443}, we find the largest discrepancy in each systematic set and add them in quadrature. The detector-related systematics (calibration, charge uncertainty, and threshold) are consistently small across the halo parameters. The binning-scheme and modeling systematics tend to dominate the total envelope instead, though which of the two dominates depends on the parameter and the direction of the shift. Table \ref{tab:haloRes} shows the resulting total systematic uncertainty for each halo parameter.




\subsubsection{Assumptions on the injected electron spectrum}\label{sec:assumptions}

The efficiency $\eta$ depends on the assumed shape of the injected electron spectrum, in particular on its cutoff energy $E_c$ and minimum energy $E_{\min}$, which are not constrained by our data. The emission detected by HAWC ($\sim$1--40\,TeV, mostly from inverse Compton scattering on the CMB) is produced by electrons of roughly 10--150\,TeV, so the data constrain the injected spectrum only in this range, while $\eta$ is set by the total injected power in Eq. \ref{eq:pulsarPower}. 

For the hard electron index that we obtain ($\alpha_e\approx0.6$ for our main $f_{\rm hit}$ result, which we use as the reference in this section), the integrand $E^{1-\alpha_e}e^{-E/E_c}$ peaks near the cutoff, and the injected power is dominated by electrons close to $E_c$. As a result, $\eta$ is insensitive to the minimum injection electron energy: raising $E_{\min}$ from 1\,GeV to 1\,TeV changes the injected power by only 0.1\%. This would not be the case for a soft spectrum ($\alpha_e\gtrsim2$), for which most of the power resides at low energies.

The cutoff energy, on the other hand, is degenerate with $\alpha_e$. A different cutoff can be compensated by a different index while leaving the spectrum in the energy range probed by HAWC nearly unchanged. To estimate the impact of this degeneracy without regenerating the templates, we fixed $E_c$ to alternative values and found the $\alpha_e$ and normalization that best reproduce our best-fit injection spectrum over 10--150\,TeV, and then computed the corresponding total injected power. A cutoff at 50\,TeV would require a harder matched index ($\alpha_e\approx0.1$) and lower $\eta$ by a factor of $\sim$0.8--0.9, while a cutoff at 300\,TeV would require a softer matched index ($\alpha_e\approx0.9$) and raise $\eta$ by a factor of $\sim$1.3--1.5, depending on the exact energy range and weighting used in the matching. Using the EE result ($\alpha_e\approx0.9$) as the reference gives very similar factors for $\eta$ (0.8--0.9 and 1.3--1.4, respectively), and a change of only 0.5\% for $E_{\min}$ raised to 1\,TeV. Much higher cutoffs would increase the number of electrons above $\sim$150\,TeV and hence the gamma-ray emission above $\sim$50\,TeV, where it is constrained by our highest-energy flux point and upper limit (Fig.~\ref{fig:sed}). These variations are comparable to the systematic uncertainty on $\eta$ from the assumed energy density of the infrared and optical photon fields discussed above.

Because the data do not constrain $E_c$, the size of this effect depends on the range of cutoffs considered, and changing $E_c$ changes the meaning of $\alpha_e$ rather than the precision with which it is measured. We therefore do not include it in the systematic uncertainties of Table~\ref{tab:haloRes}, and instead quote $\eta$ and $\alpha_e$ for a fixed injection spectrum. We adopt $E_c=100$\,TeV and $E_{\min}=1$\,GeV for consistency with our analysis of the Geminga and Monogem halos \citep{hawcGeminga2024}, so that the efficiencies of these three objects can be compared directly. 

\section{Discussion}\label{sec:discussion}
The new reconstructed HAWC data confirms the existence of an extended component in the region of IC 443 that is independent from the emission of the SNR. 
Before discussing further evidence of this new emission being a halo, we review the scenario of the illumination of a molecular cloud near IC 443 by accelerated cosmic rays. 

\subsection{Molecular Cloud illuminated by Cosmic Rays}

\begin{figure}[!htbp]
	\centering
	\includegraphics[scale=0.5]{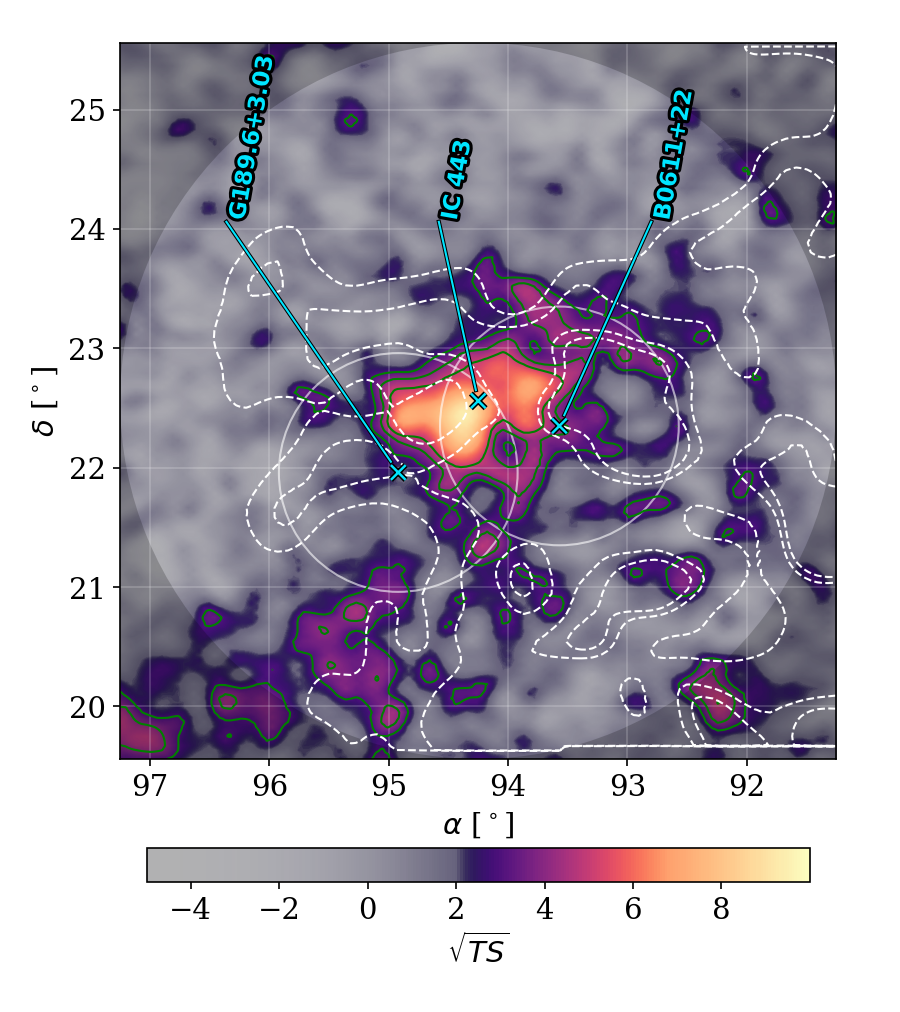}
	\includegraphics[scale=0.5]{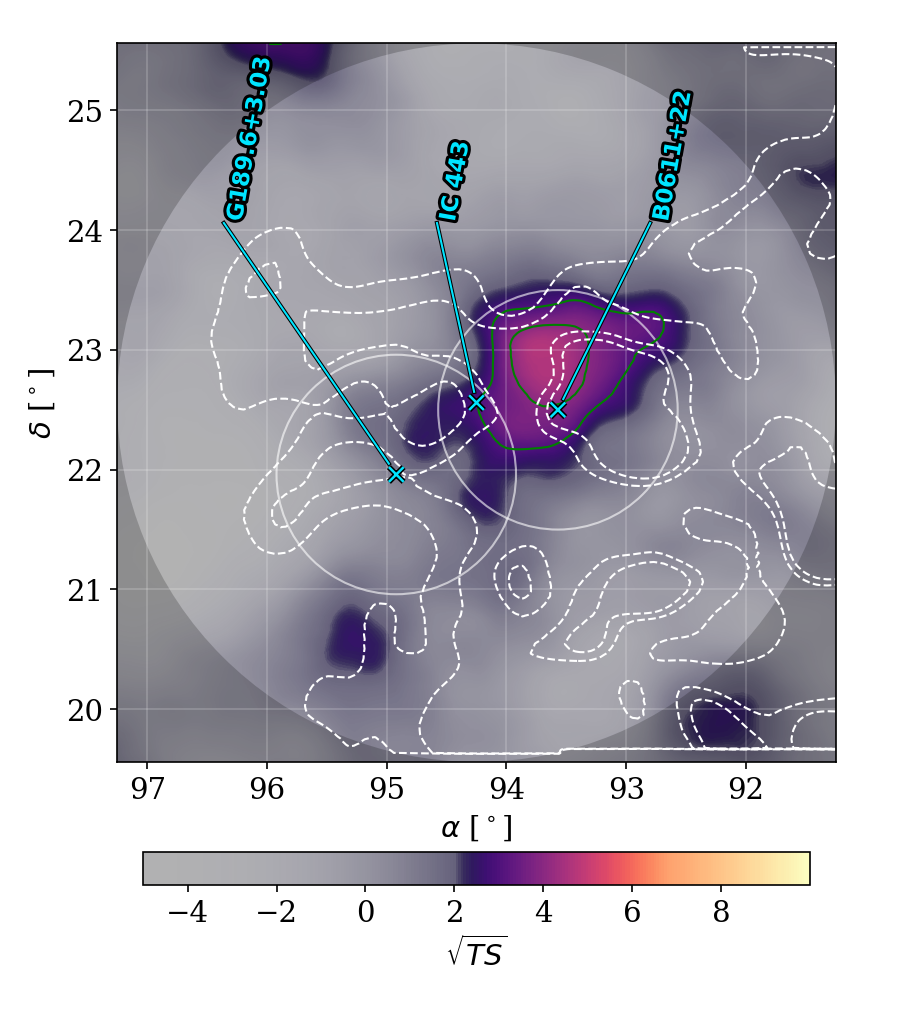}
	\caption{\textbf{Left:} A zoom version of \ref{fig:sigMapRegion} overlayed with white contour lines that show the molecular gas in the region from the HI4PI survey as we also used in \cite{hawcIC443}. The contour lines are for the velocity range between 3.5 - 10 km s$^{-1}$. \textbf{Right:} Residual Map after subtracting the contribution of the diffuse emission, the IC 443 point source and molecular gas. The residual map still shows some emission left that is not accounted for in the model.}\label{fig:resGas}
\end{figure}

The first option is the same that we checked in \cite{hawcIC443}. We found that IC 443 in principle could have energy to illuminate molecular gas further away from the SNR. The cosmic-ray illumination of nearby molecular gas was tested by using the same gas template model based on the HI4PI survey~\citep{hi4pi}. Doing the same analysis as in \cite{hawcIC443}, where the morphology of the extended source was assumed to be the one from the gas template and the spectrum described as a simple power law, we get a normalization of $(2.7\pm0.4)\times10^{-13}$~TeV$^{-1}$ cm$^{-2}$ s$^{-1}$ and an index of $-2.49^{+0.07}_{-0.08}$, consistent with the result in \cite{hawcIC443}. The residual skymap of this fit is shown in Fig. \ref{fig:resGas} and still shows some significant emission left, meaning there is still at least a component missing to explain the observed data. 

\subsection{Evidence of a new TeV halo}

The halo model that we tested in the analysis is in essence a diffusion model. The data prefers this model, based on its BIC value,  but that alone does not identify nor deny the existence of a TeV halo. For that we need to look at the physical implications of the model and see if there are other pieces of evidence that can strengthen the case for the source to be a TeV halo.

According to \cite{halos2}, as we summarized in the introduction, a true TeV halo has certain properties:
\begin{itemize}
	\item The pulsar has an age of around 100kyr; B0611+22 has a characteristic age of 89kyr.
	\item The pulsar has escaped the SNR region. We did not find in the literature any indication of another SNR around this pulsar. The only known SNRs in the region are IC 443 and G189.6+3.3, both of which do not spatially overlap with the observed HAWC extended source.
	\item The diffusion coefficient around the halo is suppressed, as found for Geminga and Monogem. This is not part of the definition in \cite{halos2}, but it supports the analogy with the known halos. The new results show a $\log_{10} D_0 \sim 27$, which at an electron energy of 100 TeV, it is around $\log_{10} D \sim 28$, smaller by two orders of magnitude compared to the interstellar medium, which is around $\log_{10} D \sim 30-31$.
	\item The electron energy density is smaller compared to the average energy density of the interstellar medium of $0.1 \, {\rm eV \, cm^{-3}}$. Integrating the electron energy distribution of our fit, from 1 GeV to 500 TeV, we find an energy density value of $6.2\times10^{-4} \, {\rm eV \, cm^{-3}}$, which is smaller by two orders of magnitude of the interstellar medium one. 
	\item The PWN is smaller than the halo. In the case of B0611+22, no X-ray PWN has been detected.  Observations from XMM-Newton set an upper limit on the X-ray efficiency of $<10^{-5}$ \citep{psrb0611radioxrays} , consistent with a PWN too compact and faint to resolve at 3.5 kpc. The TeV emission at $\sim$56~pc scale is therefore best explained by electrons that have diffused into the ISM.
\end{itemize}

All these five points are what show us that the extended emission observed by HAWC is a strong candidate to be a new TeV halo.

The spectrum of the extended source also supports this interpretation. With a photon index of $-2.55^{+0.05}_{-0.06}$, it is markedly harder than that of IC 443 ($-3.22\pm0.07$), and hard TeV spectra are characteristic of the known halos. The corresponding electron injection index, $\alpha_e=0.6\pm0.4$, is however extreme. Diffusive shock acceleration at the pulsar wind termination shock predicts $\alpha_e\gtrsim2$~\citep{Drury1983}, so such a hard spectrum requires either a different acceleration mechanism, such as relativistic magnetic reconnection in the striped wind, which can produce power laws with $\alpha_e<2$~\citep{Guo2014}, or a propagation effect, such as energy-dependent escape from the PWN that preferentially releases the highest-energy electrons into the halo~\citep{kawanaka2011,hinton2011}.
We note that HAWC constrains only electrons within a factor of a few of the assumed 100~TeV cutoff, so $\alpha_e$ mainly describes the curvature of the electron spectrum near the cutoff and should not be extrapolated far below $\sim$1\,TeV in electron energy. The GeV upper limits (Section~\ref{sec:fermiObs}) probe electrons of $\sim$2--20\,TeV, only slightly below this range. Observations above 100~TeV will be needed to test the shape of the injected spectrum.

\subsubsection{Fermi-LAT observations}\label{sec:fermiObs}
\begin{figure}[!htbp]
\centering
\includegraphics[scale=0.5]{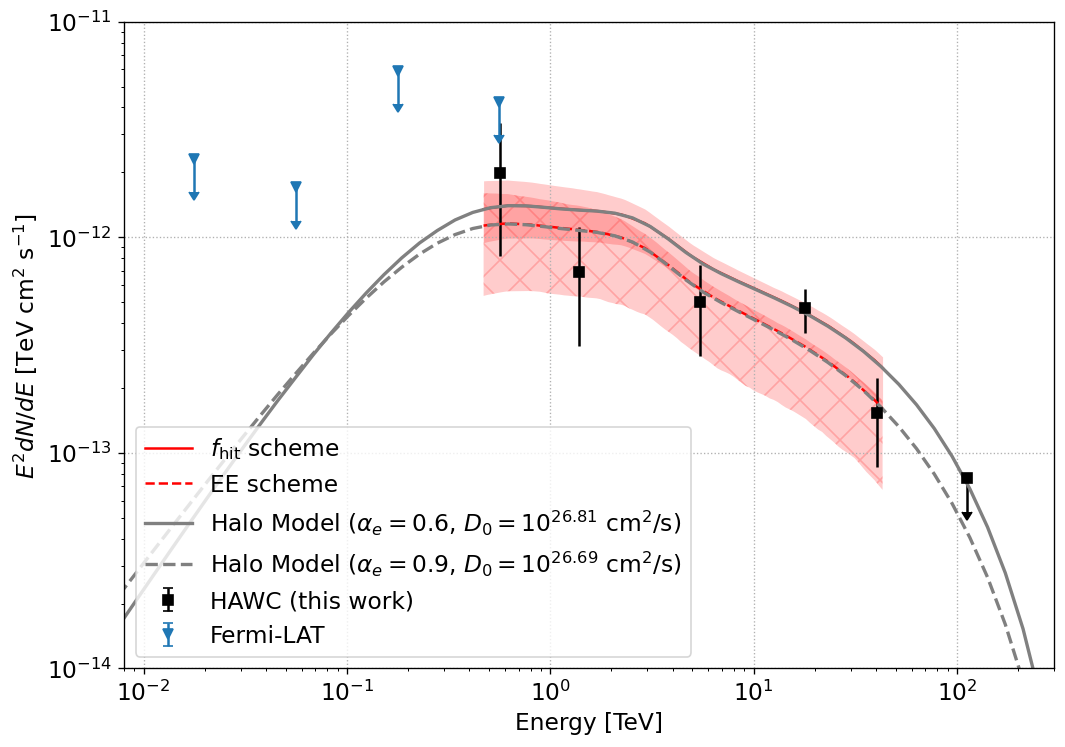}
\caption{\textit{Fermi}-LAT upper limits of the region of the extended source. The limits are consistent with the expected emission from the halo model. The red curves show the best-fit halo model for the $f_{\rm hit}$ (solid) and EE (dashed) schemes in the energy range covered by HAWC, with statistical uncertainty bands. The gray curves extend the same best-fit models, computed with EDGE, over the full energy range ($\alpha_e=0.6$, $D_0=10^{26.81}$~cm$^2$\,s$^{-1}$ and $\alpha_e=0.9$, $D_0=10^{26.69}$~cm$^2$\,s$^{-1}$, respectively).}
\label{fig:sedMW}
\end{figure}

Observations of the region with the Large Area Telescope on board the \textit{Fermi} Gamma-ray Space Telescope (\textit{Fermi}-LAT) have detected IC 443 \citep{fermiIC443} and, more recently, SNR G189.6+3.3 \citep{michailidisG189}. No hint of another extended source in the region has been seen with \textit{Fermi}-LAT data. We decided to perform an analysis and test if the halo model is consistent with the non-detection of the putative halo in the GeV range. 
In principle, at the energies that \textit{Fermi}-LAT probes, we expect the size of the halo to be larger, but also fainter. Running the \textit{Fermi}-LAT analysis  (see appendix \ref{sec:fermi}), we obtained upper limits for a source that we assumed to be $0.9^{\circ}$ in extension, which we show in Fig.\ref{fig:sedMW}. The size of the extension is based on the HAWC result and hence conservative. However, a larger size will make \textit{Fermi}-LAT upper limits less constraining since \textit{Fermi}-LAT loses sensitivity in the search of larger structures. The upper limits agree well with the expected flux from the halo model that we use.

\subsubsection{Comparison with other TeV halos}

The population of detected TeV halos is not large. So far in the literature we have found two confirmed halos, Geminga and Monogem, and three sources that are halo candidates, J0622+3749, J0359+5414, J0248+6021. The candidate sources have halo-like characteristics comparable to the confirmed population; J0622+3749 in particular has no PWN counterpart detected in any waveband. J0359+5414 remains the most marginal case, given its comparatively young age and the relic-PWN alternative explicitly raised in its discovery paper \citep{hawcJ0359}. J0248+6021 has also no PWN detected in X-rays, however based on its age it is still possible the observed gamma-ray is coming from the relic PWN \citep{lhaasoJ0248}. 

\begin{figure}[!htbp]
	\centering
	\includegraphics[scale=0.6]{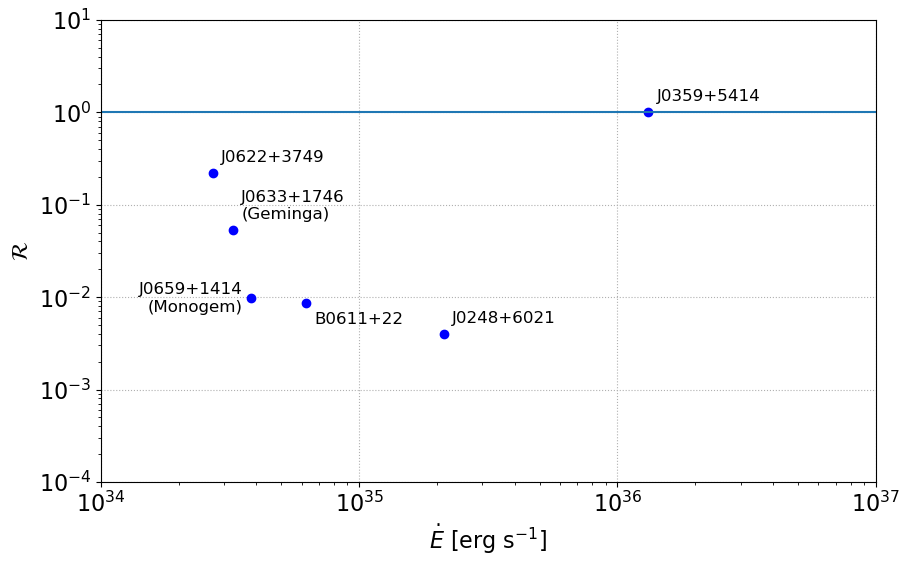}
	\caption{Halo population according to the definition by \cite{halos2}. On the y-axis, $\mathcal{R}$ is the ratio of the electron energy density to the average energy density of the interstellar medium. The x-axis is the spin-down luminosity $\dot{E}$ of the pulsar. Pulsars below the blue line are consistent with being TeV halos. Pulsar J0359+5414 could be in a transition state from PWN to halo, explaining its position in the graph. B0611+22 lies well below $\mathcal{R}=1$, in the same region as the confirmed halos Geminga and Monogem, which supports the interpretation of the extended emission seen by HAWC as a halo.}\label{fig:halos}
\end{figure}

Table \ref{tab:halos} shows the properties of the pulsars that are associated with TeV halos.  In order to calculate the electron energy density of the halos, $\epsilon_e$, we need the injection energy of the electrons,$E_{\rm inj}$ and the volume, $V$, where the electrons are diffusing. The injection energy can be calculated as $E_{\rm inj}=\dot{E_e} \tau_c$, where $\dot{E_e} = \eta \dot{E}$, with $\dot{E}$ being the current spin-down luminosity \citep{halos2}. All together, it becomes:
\begin{equation}
	\epsilon_e = \frac{3 \dot{E_e} \tau_c}{4\pi R^3_{\rm diff}}.
	\label{eq:epse}
\end{equation}
Fig. \ref{fig:halos} shows the ratio $\mathcal{R}=\epsilon_e/\left <\epsilon_{ISM} \right>$ as a function of the spin-down luminosity $\dot{E}$ of the pulsars, similar to how it was presented in \cite{halos2}. The ratio $\mathcal{R}$ is calculated since we expect the electron energy density to be smaller than the average ISM energy density. This indicates that the pulsar is no longer dominating the dynamics of the region. The $\mathcal{R}$ value close to 1 from J0359+5414 indicates that the emission could still be from the PWN or that this system is still in the phase where the pulsar and PWN are escaping the SNR environment \citep[Stage 2 in][]{halos2}. In the case of J0248+6021, the low value of $\mathcal{R}$ suggests that the emission observed in \cite{lhaasoJ0248} has its origin from a TeV halo.

\begin{deluxetable*}{lccccccc}[!htbp]
\tablewidth{0pt}
\tablecaption{Properties of pulsars associated with confirmed or candidate TeV halos.\label{tab:halos}}
\tablehead{
\colhead{Pulsar} & \colhead{$\tau_c$} & \colhead{Distance} & \colhead{$\dot{E}$ } & \colhead{$R_{\rm diff}$} & \colhead{$\eta$} & \colhead{$\epsilon_e$} & \colhead{Reference} \\
 & [kyr] & [kpc] & [$\times10^{34}$erg s$^{-1}$] &  [pc] & & [$\times10^{-3}$eV cm$^{-3}$] &
}
\startdata
Geminga & 342 & 0.19 & $3.25$ & 28.1 & 0.066 (0.038) & $5.3$ ($3.0$) & \citep{hawcGeminga2024} (this work) \\
Monogem & 111 & 0.28 & $3.80$ & 32.9 & 0.051 & $0.97$ & \citep{hawcGeminga2024} \\
J0622+3749 & 208 & 1.6 & $2.71$ & 25.4 & 0.4 & $22$ & \citep{lhaasoJ0622} \\
J0359+5414 & 75 & 3.45 & $132$ & 25.0 & 0.1 & $100$ & \citep{hawcJ0359} \\
J0248+6021 & 62 & 2 & $21.3$ & 40.0 & 0.012 & $0.40$ & \citep{lhaasoJ0248} \\
B0611+22 & 89 & 3.5 & $6.24$ & 56.0 & 0.17 & $0.89$ & this work \\
\enddata
\tablecomments{$\eta$ is the efficiency factor of the pulsar's spin-down luminosity going into the injected electron population. $\epsilon_e$ is computed from Eq.~\ref{eq:epse} using the characteristic age $\tau_c$ uniformly across the sample, since a dynamical-age correction requires an assumption on the initial spin-down timescale $\tau_0$ that is not consistently available for the literature pulsars; these values should therefore be treated as upper-bound, order-of-magnitude estimates. For B0611+22, using the dynamical age instead ($t=77.3$~kyr) gives $\epsilon_e=0.77\times10^{-3}\,{\rm eV\,cm^{-3}}$, and integrating the actual fitted electron distribution (rather than this analytic estimate) gives $\epsilon_e=0.62\times10^{-3}\,{\rm eV\,cm^{-3}}$ (see Section~\ref{sec:discussion}). For Geminga, the value in the parenthesis is our own refit (Section~\ref{sec:discussion}); the primary value is from \citet{hawcGeminga2024}. The efficiencies of J0622+3749, J0359+5414 and J0248+6021 were derived with different assumptions on the injected electron spectrum and are comparable with ours only at the order-of-magnitude level (Section~\ref{sec:assumptions}).}
\end{deluxetable*}

\subsection{LHAASO comparisons and an update on G189.6+3.3}
\begin{figure}[!htbp]
\centering
	\includegraphics[scale=0.5]{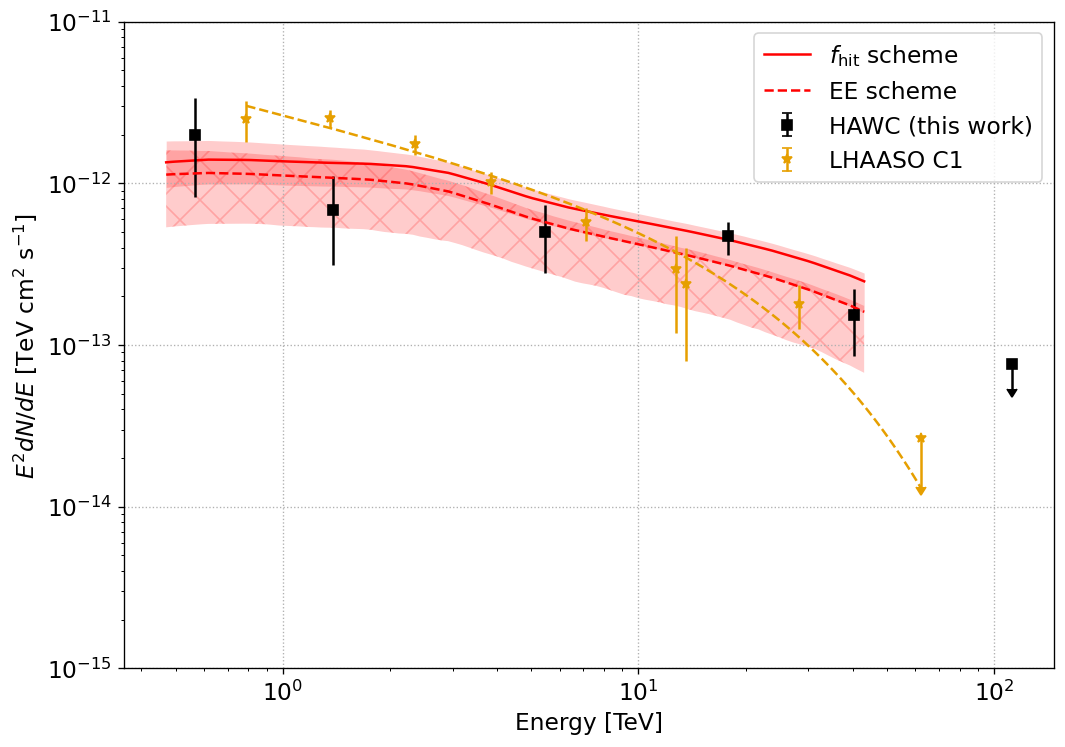}
	\caption{Comparison of the measured spectra between HAWC and LHAASO's C1 source. LHAASO measures a slightly higher flux than HAWC at low energies and the flux drops at high energies based on their upper limit at $\sim$70 TeV.}\label{fig:sedLHAASO}
\end{figure}

The extended component found by LHAASO is located closer to the position of IC 443. Looking at Fig. \ref{fig:extSMap}, we can see that their extended component (named C1 in their paper) overlaps with the observed HAWC source and the SNR G189.6+3.3. In \cite{lhaaso2026IC443}, they assumed a possibility that the emission was coming from G189.6+3.3 and that it was hadronic. They also tried a possible leptonic model, without invoking a source, finding that it was also possible to explain the SED with such model. Based on our observations, it could be that the emission they are seeing is a combination of both the SNR G189.6+3.3 and the source that we are observing, which if it is a halo, it could explain why their leptonic model also works. The spectrum measured by LHAASO is compared to the observed HAWC spectrum in Fig. \ref{fig:sedLHAASO}, with the caveat that the two analyses assume different spatial models for the source. At low energies, where most of the contribution from G189.6+3.3 comes from, this can explain why the flux is higher compared to HAWC's flux value, while at high energies, due to the morphology used in their measurement, they could be missing some emission.

Furthermore, from the same Fig. \ref{fig:resHalo}, we can see that inside the region of the SNR G189.6+3.3, there's the hint of a hotspot that was not observed in \cite{hawcIC443}. Previously, we calculated upper limits on the whole region of the SNR. 

\begin{figure}[!htbp]
	\centering
	\includegraphics[scale=0.4]{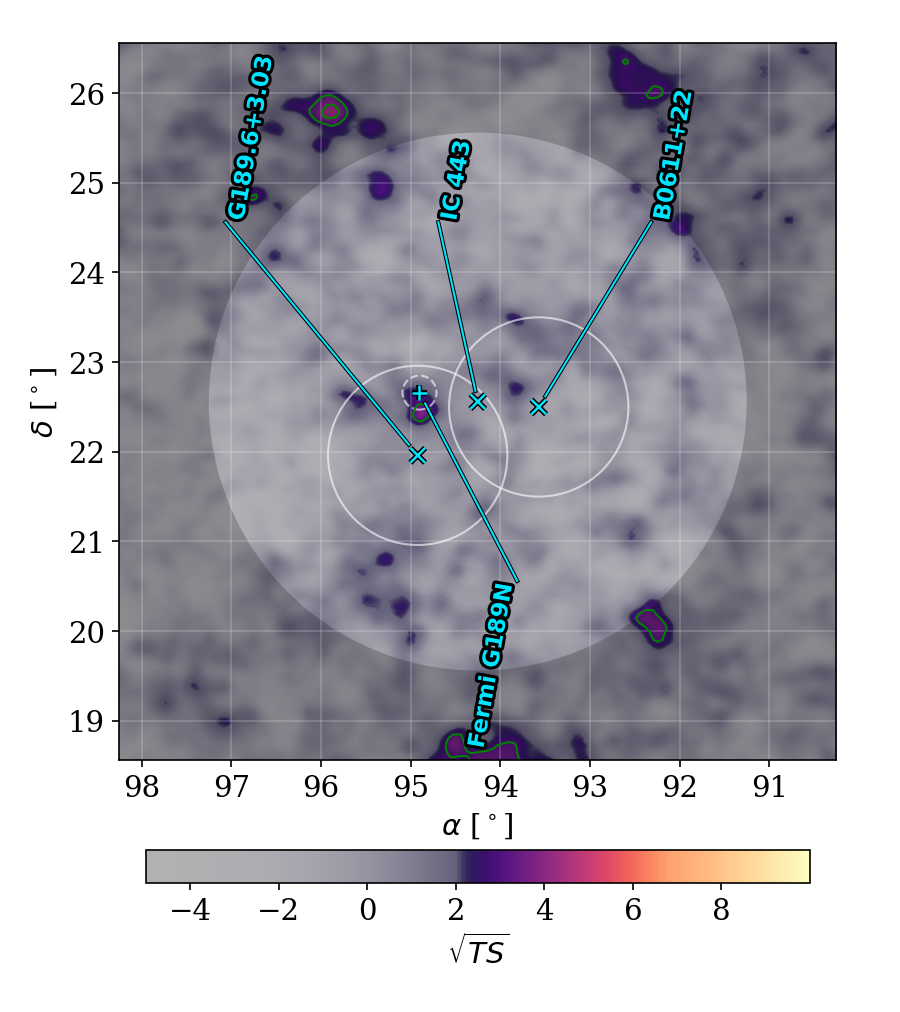}
	\includegraphics[scale=0.5]{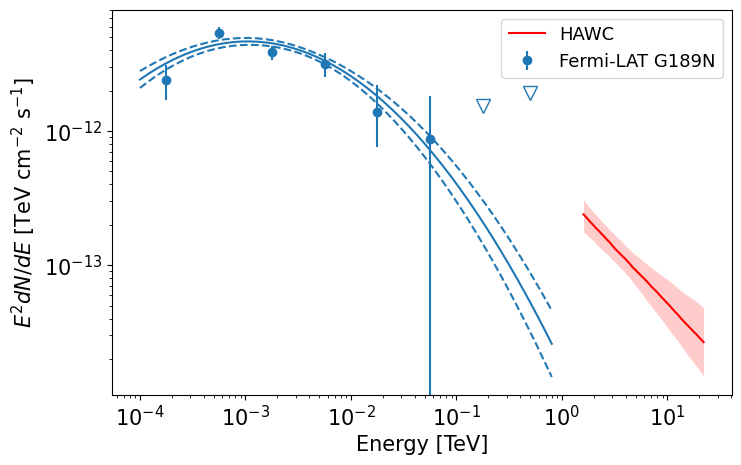}
	\caption{\textbf{Left:} HAWC residual significance map after subtracting the best-fit model (Model 4: GDE, Geminga, IC 443 and the halo) and assuming and index of $-2.9$. The G189.6+3.3 hotspot is not included in this model and is therefore visible in the residuals. The measurement from \textit{Fermi}-LAT, Fermi G189N, overlaps spatially with the 3.4$\sigma$ HAWC hotspot. \textbf{Right:} SED measured by Fermi and HAWC of the G189N component. Although the log-parabola model doesn't overlap with HAWC's measurements, the data are still consistent, with the HAWC measurement being below the \textit{Fermi}-LAT upper limits. }\label{fig:hawcfermiG189}
	
\end{figure}

While preparing this manuscript, \textit{Fermi}-LAT published new results on their observations of G189.6+3.3 \citep{michailidisG189}. They showed that the emission in the MeV-GeV range can be described as two components. The northern one, called G189N, is modeled as a Gaussian centered at (94.92$^{\circ}$, 22.66$^{\circ}$) in celestial coordinates, with a width of 0.19$^{\circ}$, overlapping with an H-$\alpha$ filament, S249. The HAWC hotspot overlaps with these two objects as seen in Fig. \ref{fig:hawcfermiG189}. We added a point source to our model at the location of the hotspot. The BIC of Model 5 was better than our model with a 2D Gaussian (Model 3) with a $\Delta {\rm BIC}=19.98$ in favor of the model that includes the new hotspot but not better than the model with the halo (Model 4) with a $\Delta {\rm BIC}=10.12$ in favor of the model with the halo. The TS between Model 4 and Model 5 is 16.24, corresponding to a significance of 3.4$\sigma$ for the two additional free parameters (normalization and index). The best parameter results of this model for this hotspot are a normalization value of $(3.3\pm0.8)\times10^{-14}$ TeV$^{-1}$ cm$^{-2}$ s$^{-1}$ at 10 TeV and index of $-2.88^{+0.13}_{-0.15}$. The left panel of Fig.~\ref{fig:hawcfermiG189} shows the residual map of Model 4, which does not include the new hotspot, computed assuming a point source with a power-law index of $-2.9$, close to the measured index of the new hotspot. This map differs from Fig.~\ref{fig:resHalo} only in the assumed index ($-3.1$ there); the harder index makes the hotspot more significant.

The right panel of Fig.~\ref{fig:hawcfermiG189} compares the HAWC spectrum of the hotspot with the \textit{Fermi}-LAT measurement of G189N. The log-parabola that describes G189N in the MeV--GeV range \citep{michailidisG189} falls steeply above a few GeV and, extrapolated to TeV energies, lies about an order of magnitude below the HAWC flux, so a single log-parabola cannot describe both measurements. The HAWC flux is, however, below the \textit{Fermi}-LAT upper limits at a few hundred GeV, so the two data sets are not in tension. If the hotspot is associated with G189N, this would require an additional, harder component that dominates above $\sim$100\,GeV. Our own \textit{Fermi}-LAT analysis above 10\,GeV (Appendix~\ref{sec:fermi}) points in this direction: the region of S249 requires a compact component with a power-law index of $-2.05\pm0.26$, harder than the log-parabola at these energies. Given the modest significance of the HAWC hotspot (3.4$\sigma$), more TeV observations are needed to establish this connection.

\section{Conclusions}\label{sec:conclusion}

The TeV observations of the IC 443 region have uncovered the existence of a new source that is emitting gamma-rays over an extended region. The emission is independent from IC 443, with a spectrum that is harder ($-2.55^{+0.05}_{-0.06}$) than the SNR's spectrum ($-3.22\pm0.07$) in the TeV range, assuming a simple power law.

Our analysis indicates that this source, with a TS=61.2, is a strong candidate to be a TeV halo, having a diffusion radius at an electron energy of 100~TeV of 56~pc (1$^{\circ}$ size at 3.5 kpc) around the middle-age (89~kyr) pulsar B0611+22. Other possibilities, such as CR illumination of MC and unresolved sources, could not explain the observed morphology nor the flux level. Furthermore, although \textit{Fermi}-LAT observations do not detect the source, the measured upper limits are consistent with the tested halo model. 
The new TeV halo candidate joins a population of only two confirmed and three candidate TeV halos. The observed diffusion coefficient of $\log_{10} (D) \sim 28$ at electron energy of 100~TeV, as well as the estimated electron energy density of $6.2\times10^{-4}$ eV cm$^{-3}$, are below the corresponding values associated to the interstellar medium, indicating the pulsar is not dominating the dynamics of the region anymore.

LHAASO's results also show an extended source, however, the observed morphology is different from our observations. We argue that one possibility is that their measurement is a combination of both the putative TeV halo and SNR G189.6+3.3. From the residual maps, we can see that LHAASO's measured morphology overlaps with both sources. 

Interestingly, HAWC has a marginal detection of a hotspot located inside the region of SNR G189.6+3.3. This hotspot overlaps with a H-$\alpha$ filament, associated with the ionized cloud S249, which was recently detected at GeV energies by \textit{Fermi}-LAT. Increased HAWC exposure and a multi-wavelength follow-up will help resolve the nature of the G189.6+3.3 hotspot and further establish B0611+22's place among the small but growing population of TeV halo candidates.

\begin{acknowledgments}
We acknowledge the support from: the US National Science Foundation (NSF); the US Department of Energy Office of High-Energy Physics; the Laboratory Directed Research and Development (LDRD) program of Los Alamos National Laboratory; Consejo Nacional de Ciencia y Tecnolog\'{i}a (CONACyT), M\'{e}xico, grants LNC-2023-117, 271051, 232656, 260378, 179588, 254964, 258865, 243290, 132197, A1-S-46288, A1-S-22784, CF-2023-I-645, c\'{a}tedras 873, 1563, 341, 323, Red HAWC, M\'{e}xico; DGAPA-UNAM grants IG101323, IN111716-3, IN111419, IA102019, IN106521, IN114924, IN110521 , IN102223; VIEP-BUAP; PIFI 2012, 2013, PROFOCIE 2014, 2015; the University of Wisconsin Alumni Research Foundation; the Institute of Geophysics, Planetary Physics, and Signatures at Los Alamos National Laboratory; Polish Science Centre grant, 2024/53/B/ST9/02671; Coordinaci\'{o}n de la Investigaci\'{o}n Cient\'{i}fica de la Universidad Michoacana; Royal Society - Newton Advanced Fellowship 180385; Gobierno de España and European Union-NextGenerationEU, grant CNS2023- 144099; The Program Management Unit for Human Resources \& Institutional Development, Research and Innovation, NXPO (grant number B16F630069); Coordinaci\'{o}n General Acad\'{e}mica e Innovaci\'{o}n (CGAI-UdeG), PRODEP-SEP UDG-CA-499; Institute of Cosmic Ray Research (ICRR), University of Tokyo. H.F. acknowledges support by NASA under award number 80GSFC21M0002. C.R. acknowledges support from National Research Foundation of Korea (RS-2023-00280210). We also acknowledge the significant contributions over many years of Stefan Westerhoff, Gaurang Yodh and Arnulfo Zepeda Dom\'inguez, all deceased members of the HAWC collaboration. Thanks to Scott Delay, Luciano D\'{i}az and Eduardo Murrieta for technical support.
\end{acknowledgments}





%
\facilities{HAWC}

\software{Threeml \citep{threeml}, HAL \citep{hal}}


\appendix
\section{\textit{Fermi}-LAT Analysis}\label{sec:fermi}

The \textit{Fermi}-LAT data that we analyze is the newest reconstructed P8R3 Source data. We select data observed from August 4, 2008 to February 22, 2024. Similar to most Fermi analyses, we select data with zenith values smaller than 90$^{\circ}$, to suppress photons coming from Earth's atmosphere; we select events with \texttt{((DATA\_QUAL>0)\&\&(LAT\_CONFIG==1)\&\&(ABS(ROCK\_ANGLE)<52)} to select good time intervals. The center of the ROI in our Fermi analysis is the position of IC443. The ROI has 6$^{\circ}$ of width, with 0.05$^{\circ}$ spatial bins. We bin the data in 4 logarithmic energy bins in the range from 10 GeV to 1 TeV.  We rely on \texttt{fermipy} to perform the likelihood analysis. The instrument response function (IRF) adopted is P8R3 SOURCE V3. For the diffuse background emission, we use the Galactic diffuse model \texttt{gll\_iem\_v07.fits} and the isotropic background spectrum
\texttt{iso\_P8R3\_SOURCE\_V3\_v1.txt} as recommended by the Fermi-LAT collaboration. The background model also includes all 4FGL catalog sources within a 10$^{\circ}$ box.

To check for emission around the pulsar B0611+22, we first modeled the emission from IC 443 and G189.6+3.3. We fixed IC 443's morphology and spectral shape to the values in the 4FGL catalog (4FGL J0617.2+2234e, a RadialGaussian source with a LogParabola spectrum), leaving only the normalization and the $\alpha$ parameter free; we find $\alpha=2.62\pm0.06$, a normalization of $(5.13\pm0.51)\times10^{-12}\,{\rm MeV^{-1}\,cm^{-2}\,s^{-1}}$, and a detection significance of TS$\,=2651$.

For G189.6+3.3, we removed the catalog source associated with it (4FGL J0620.1+2246) and instead modeled the region with two power-law components. The first, broader component (a RadialDisk of radius $0.54^{\circ}$, centered at RA $95.16^{\circ}$, Dec $21.89^{\circ}$) has a normalization of $(1.05\pm0.65)\times10^{-12}\,{\rm MeV^{-1}\,cm^{-2}\,s^{-1}}$, index $-1.92\pm0.17$, and TS$\,=68.7$; a standalone extension fit of this component under a Gaussian assumption gives $\sigma=0.70\pm0.10^{\circ}$ (TS$_{\rm ext}=57.5$), confirming it is significantly extended. This component alone left residual emission at the position of the H-$\alpha$ filament S249, requiring a second, more compact component (a RadialGaussian centered at RA $94.92^{\circ}$, Dec $22.67^{\circ}$) with a normalization of $(1.16\pm1.08)\times10^{-12}\,{\rm MeV^{-1}\,cm^{-2}\,s^{-1}}$, index $-2.05\pm0.26$, and TS$\,=28.8$. We fixed the width of this second component to $0.20^{\circ}$, close to the $0.19^{\circ}$ reported by \citep{michailidisG189} for the same feature.

We then searched for emission around B0611+22, fixing its position to the pulsar's ATNF coordinates (RA $93.57^{\circ}$, Dec $22.49^{\circ}$) and assuming a power-law spectrum with index fixed at 2.5, based on HAWC observations. We tested both a point-source hypothesis and an extended, 2D-Gaussian hypothesis with a width of $0.9^{\circ}$, based on the HAWC $R_{\rm diff}$ estimate. Neither showed significant emission (TS$\,=0.00$ for the point source, TS$\,=2.26$ for the extended source), so we computed 95\% CL upper limits via Wilks' theorem for the extended-source case, which we show in Fig.~\ref{fig:sedMW}.


\bibliography{biblio.bib}
\bibliographystyle{aasjournalv7}



\end{document}